\pdfoutput=1
\documentclass[11pt]{article}

\usepackage[preprint]{acl}

\usepackage{times}
\usepackage{latexsym}
\usepackage[T1]{fontenc}
\usepackage[utf8]{inputenc}
\usepackage{microtype}
\usepackage{inconsolata}

\usepackage{graphicx}
\usepackage{amsmath}
\usepackage{amssymb}
\usepackage{booktabs}
\usepackage{multirow}
\usepackage{array}
\usepackage{adjustbox}

\usepackage{xcolor}
\newcommand{\hh}[1]{}
\newcommand{\me}[1]{}
\newcommand{\rev}[1]{#1}

\newcommand{\todoFlag}[2]{}
\newcommand{\noteLogic}[1]{}
\newcommand{\noteCite}[1]{}
\newcommand{\noteName}[1]{}
\newcommand{\logicTag}[1]{}

\title{LaMR: Latent Memory for Long-Horizon Recommendation Agents}

\author{
  Chengliang Liu \quad Haohao Qu \quad Wenqi Fan\thanks{\,Corresponding author.} \quad Qing Li \\
  The Hong Kong Polytechnic University \\
  \texttt{cl.liu99@foxmail.com} \quad \texttt{haohao.qu@connect.polyu.hk} \\
  \texttt{wenqifan03@gmail.com} \quad \texttt{csqli@comp.polyu.edu.hk}
}

\begin{document}
	\maketitle
	
	\begin{abstract}
	Recommendation agents (RecAgents) built on large language models (LLMs) increasingly serve users over long horizons, where \rev{re-reading full histories becomes increasingly expensive.}
    Prevailing text-memory RecAgents rewrite textual memories via extra LLM calls, \rev{incurring costly generation, blocking gradients, and losing collaborative signals.}
    \rev{Continuous latent memories avoid decoding, yet RecAgents pose three obstacles: multimodal cold-start writing, fixed-capacity readout dilution, and long-horizon credit assignment without text targets.}
    We propose LaMR, maintaining user memory as a fixed-size LLM-side hidden state written, updated, and read without text decoding. A semantic--collaborative codebook (SCC) maps warm and cold items into compact continuous tokens in a shared code space; \rev{recurrent memory update (RMU) compresses each item block into a request-independent state in one generation-free pass, keeping latency flat with near-lossless compression;} \rev{anchored reading reuses SCC's code space for lightweight fine-grained lookup alongside instruction-aware LLM reasoning;} \rev{and because updates are differentiable, chain-wise next-item prediction densely supervises intermediate states from observed interactions.} Across three InstructRec benchmarks, LaMR consistently outperforms text-memory agents (up to 2.4$\times$ higher HitRate@1 at up to 1{,}247$\times$ lower steady-state serving cost), full-text LLMs, and fine-tuned raw-text readers with flat latency; ablations confirm each component.
\end{abstract}

	\begin{figure*}[!t]
	\centering
	\includegraphics[width=0.90\textwidth]{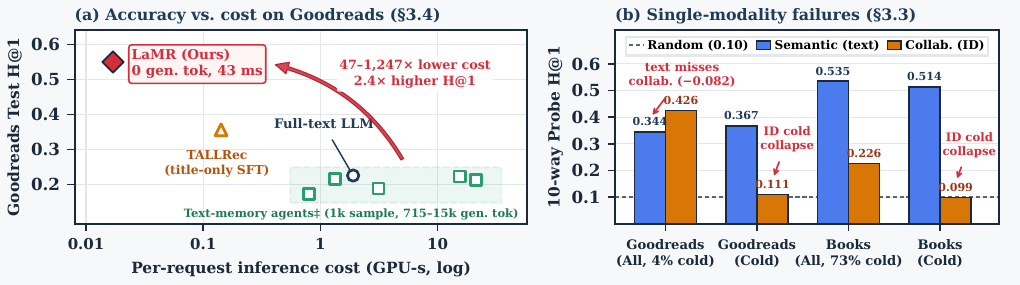}
	\caption{Empirical overview on Qwen3-8B. (a) \textbf{Goodreads accuracy vs.\ cost} (Table~\ref{tab:t2}, \S\ref{sec:efficiency}; full test, agents 1k sample where LaMR$^{\ddagger}$ is 0.5360; incremental cost): text-memory agents incur heavy overhead with low accuracy, whereas LaMR reaches far higher accuracy at flat latency. (b) \textbf{Single-modality failures} (10-candidate Top-1 H@1 probe, Table~\ref{tab:probe}): text-only underperforms collaborative signals on dense Goodreads, while IDs collapse to near-random on cold items.}
\label{fig:motivation}
\end{figure*}

\section{Introduction}\label{sec:intro}

\todoFlag{noteLogic}{Introduction}

\logicTag{Background}Recommenders built on large language models (LLMs) leverage language understanding and open-world knowledge to follow natural-language instructions \citep{tallrec,llara,instructrec}. \logicTag{Setting}More recently, LLM-based recommendation agents (RecAgents) \textbf{serve users over long horizons} as interactions \textbf{keep growing}. \logicTag{Why memory}Re-reading the full history per request quickly becomes expensive, making persistent user memory essential \citep{covemem}. \logicTag{Memory in rec}\rev{However, unlike conventional recommenders that maintain continuous states \citep{bpr,lightgcn,ssd4rec},} prevailing RecAgents store memory \textbf{as natural language} and update it via extra LLM calls \citep{iagent,memrec,remem}.

\logicTag{Textual bottleneck}\rev{Both LLM reasoning and collaborative recommendation operate natively in continuous spaces, but text-memory RecAgents force every memory update through a lossy round-trip into discrete text and back.} \rev{Serializing memory into words loses non-verbalized collaborative patterns \citep{memrec}, blocks gradients so learning falls back to hand-crafted prompts \citep{iagent,memrec} or sparse terminal-reward reinforcement learning (RL) \citep{remem}, and turns maintenance into costly autoregressive generation, repeated per request whenever updates condition on the current instruction.} \rev{As Figure~\ref{fig:motivation}(a) shows on Goodreads, rewriting textual memories token by token can even cost more than reading raw histories directly without improving accuracy.} \rev{This motivates continuous hidden-state user memory.}

\logicTag{Latent-memory obstacles}\rev{Generic latent memories compress context into continuous vectors \citep{rmt,autocompressor,gist}, removing token generation and restoring differentiability, yet break down on three coupled properties of RecAgents.} \logicTag{Write obstacle}\rev{At \textbf{write time}, compressing text alone misses collaborative structure while item IDs fail on unseen items, as Figure~\ref{fig:motivation}(b) confirms (text underperforms collaborative signals in dense regimes; IDs collapse to near-random on cold targets).} \logicTag{Read obstacle}\rev{At \textbf{read time}, a fixed-size state averages dispersed multifaceted histories, diluting fine-grained item matching.} \logicTag{Train obstacle}\rev{At \textbf{training time}, without direct text-reconstruction targets \citep{icae}, memory states are judged only by later recommendations after repeated overwrites, creating severe long-horizon credit assignment.}

\logicTag{Our method}We propose \textbf{LaMR} (Latent Memory for Long-Horizon Recommendation Agents), maintaining user memory as \textbf{fixed-size hidden states written, updated, and read without text decoding}. \rev{LaMR follows a write, update, read, and train lifecycle: the update stage ensures incremental, request-independent maintenance, while the other three stages each target one obstacle above.} \logicTag{Writing}\rev{For \textbf{writing}, a \textbf{semantic--collaborative codebook (SCC)} encodes each item into a few continuous tokens jointly driven by text and interactions, allowing cold items to inherit collaborative-aware codes from text alone.} \logicTag{Updating}\rev{For \textbf{updating}, \textbf{recurrent memory update (RMU)} compresses each block of item codes into a compact state in one generation-free pass, keeping serving cost constant as histories grow.} \logicTag{Reading}\rev{For \textbf{reading}, \textbf{anchored reading} pairs the LLM's instruction-aware readout with lightweight lookup in SCC's shared code space, mitigating fixed-capacity dilution without a separate retrieval model.} \logicTag{Training}\rev{For \textbf{training}, because updates are differentiable and every interaction supplies a ground-truth item, \textbf{chain-wise next-item prediction} densely supervises intermediate states without auxiliary reconstruction losses.}

\logicTag{Empirical preview}\rev{LaMR resolves both bottlenecks in Figure~\ref{fig:motivation}, keeping latency flat across history lengths while bridging dense-collaborative and cold-start regimes. On Books, Goodreads, and Yelp, LaMR outperforms text-memory agents at orders-of-magnitude lower cost, as well as full-text LLMs and TALLRec. Even inside the same fine-tuned Qwen3-8B reader, LaMR's 64\,KB latent state stays within 0.0014 average HitRate@1 of reading all item codes at constant latency, and surpasses 4k-token raw interaction text on all three domains, with ablations and counterfactuals verifying each module's role.}

Our main contributions are summarized as follows:
\begin{itemize}\setlength{\itemsep}{1pt}\setlength{\parskip}{0pt}
\item \textbf{LLM-maintained latent memory for long-horizon RecAgents.} \rev{We formulate long-horizon RecAgent memory as a continuously maintained hidden state without text decoding, eliminating per-request text regeneration while keeping memory updates trainable directly from recommendation feedback.}
\item \textbf{RecAgent-tailored latent memory mechanisms.} \rev{We show that a single multimodal codebook (SCC) writes warm and cold items into a shared code space, single-pass recurrent updates (RMU) preserve near-lossless compression at flat latency, anchored reading reuses that space for fine-grained lookup, and stepwise interaction labels densely train memory without text targets.}
\item \textbf{Consistent accuracy and efficiency gains.} \rev{Across three InstructRec domains, LaMR outperforms text-memory agents, full-text LLMs, and fine-tuned raw-text readers at far lower inference cost and constant latency, backed by controlled ablations and counterfactual tests.}
\end{itemize}

	\section{Method}

\subsection{Problem Setup and Framework Overview}

\begin{figure*}[!t]
\centering
\includegraphics[width=0.93\textwidth]{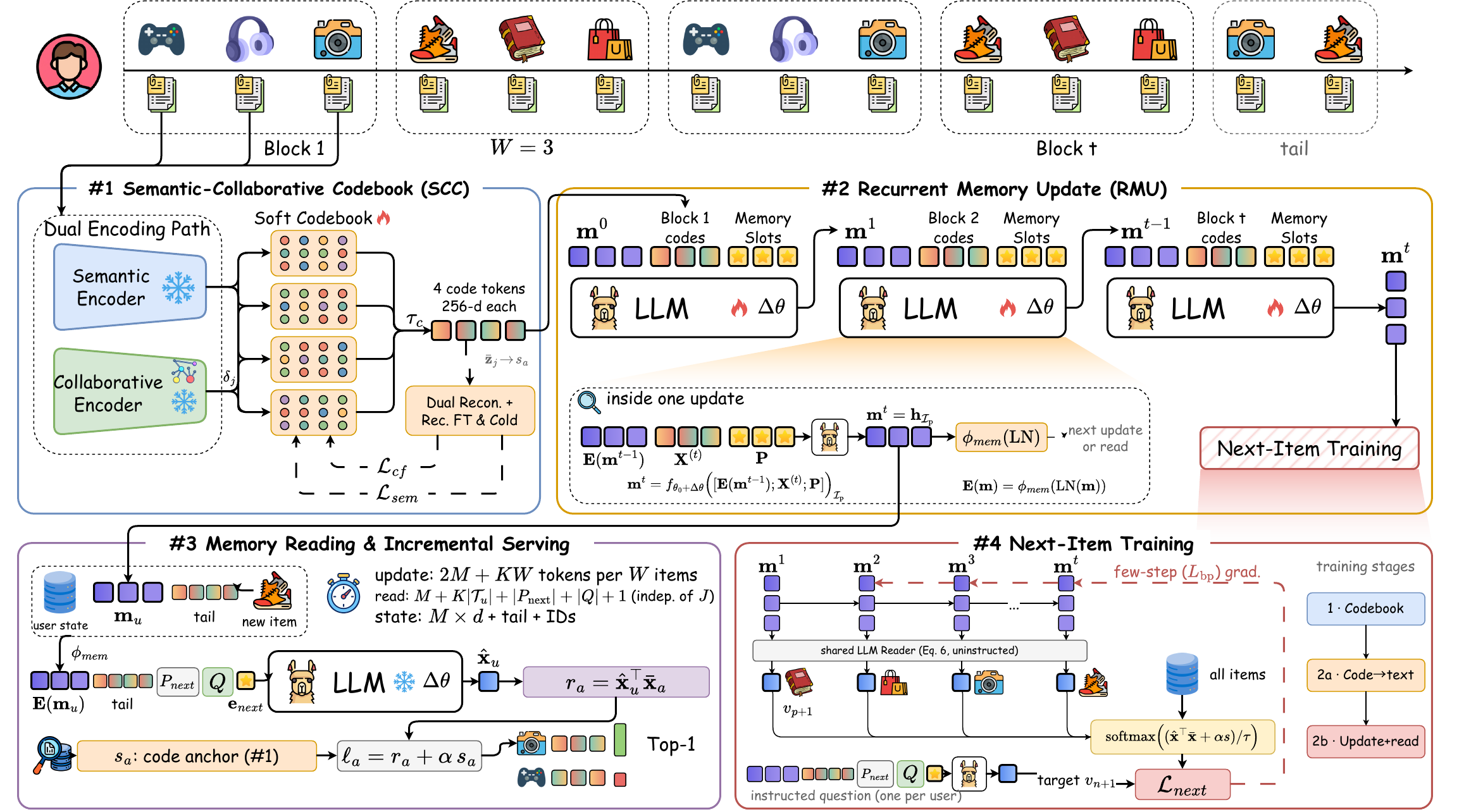}
\caption{Overview of LaMR. (1) \textbf{SCC} writes each item as four 256-d continuous soft-quantized tokens $\mathbf{Z}_j$ from semantic and collaborative signals (indicator $\delta_j$), while $\bar{\mathbf{z}}_j$ indexes $s_a$. (2) \textbf{RMU} appends $M$ memory slots after each $W$-item block; their hidden states become $\mathbf{m}^t$ and re-enter via $\phi_{\mathrm{mem}}$. (3) \textbf{Anchored Reading} scores all candidates in one pass plus $s_a$. (4) \textbf{Chain-Wise Training} supervises sampled positions via the shared reader and back-propagates up to $L_{\mathrm{bp}}$ blocks.}
\label{fig:framework}
\end{figure*}

Let $\mathcal{U}$ and $\mathcal{V}$ be the user and item sets. Over a long horizon, user $u \in \mathcal{U}$ accumulates chronological interactions $\mathcal{H}_u = (v_1, \dots, v_J)$ ($v_i \in \mathcal{V}$), where each item $j \in \mathcal{V}$ has text $o_j$ (acquisition taken as given). Given instruction $Q$ and candidate set $\mathcal{A}$, a recommendation agent scores each $a \in \mathcal{A}$ and returns $\arg\max_a \ell_a$ via an LLM backbone $f_\theta$ (hidden size $d$). Text-memory agents \citep{iagent,memrec,remem} split $\mathcal{H}_u$ into text blocks $\{c^1, \dots, c^T\}$ and autoregressively rewrite a textual state:
\begin{equation}\label{eq:problem}
\begin{adjustbox}{max width=0.88\linewidth}
$\displaystyle \begin{aligned}
m^t &\sim p_\theta(m^t \mid m^{t-1}, c^t, Q) = \prod_{l=1}^{L_m} p_\theta(m^t_l \mid m^t_{<l}, m^{t-1}, c^t, Q), \\
y &\sim p_\theta(y \mid \hat{c}, m^T, Q),
\end{aligned}$
\end{adjustbox}
\end{equation}
where $\hat{c}$ denotes candidate descriptions. Decoding into text loses non-verbalized collaborative signals, incurs $O(L_m)$ generation per update (or full regeneration when $Q$ enters), and blocks gradients.

As shown in Figure~\ref{fig:framework}, LaMR keeps the LLM as memory controller but stores a deterministic continuous state $\mathbf{m}^t \in \mathbb{R}^{M \times d}$ independent of $Q$:
\begin{equation}\label{eq:overview}
\begin{adjustbox}{max width=0.88\linewidth}
$\displaystyle \begin{aligned}
\mathbf{m}^t &= \mathcal{F}\!\left(\mathbf{m}^{t-1}, \mathbf{X}^{(t)}\right), \quad t = 1, \dots, T, \\
\ell_a &= \mathcal{R}\!\left(\mathbf{m}_u, \mathcal{T}_u, \mathcal{H}_u, Q, a\right),
\end{aligned}$
\end{adjustbox}
\end{equation}
where $T = \lfloor J/W \rfloor$, $\mathbf{m}_u = \mathbf{m}^T$ is the user's current memory, and $\mathcal{T}_u = (v_{TW+1}, \dots, v_J)$ is the uncompressed tail after the last full block. Following the four-stage lifecycle, SCC writes each item as $K = 4$ continuous code tokens and a shared retrieval index (Section~\ref{sec:scc}); RMU $\mathcal{F}$ compresses $W$-item blocks into $\mathbf{m}^t$ in one forward pass (Section~\ref{sec:rmu}); anchored reading $\mathcal{R}$ combines bounded LLM readout over $(\mathbf{m}_u, \mathcal{T}_u, Q)$ with a code-space anchor over SCC outputs (Section~\ref{sec:read}); and chain-wise next-item prediction trains one shared Low-Rank Adaptation (LoRA) adapter $\Delta\theta$ via truncated backpropagation through time (BPTT; Section~\ref{sec:opt}).

\subsection{Memory Writing: Semantic--Collaborative Codebook}\label{sec:scc}

A memory can only preserve what is written into it. Over a long horizon, item representations need to compress hundreds of text tokens into a few positions, retain collaborative signals unexplained by text, and generalize to cold items with zero interactions. Hard vector quantization collapses distinct items onto identical discrete indices and requires straight-through estimation, while single-modality addressing either fails on cold items (collaborative-only) or loses audience structure beyond text (semantic-only).

\textbf{Joint addressing with modality dropout.} SCC fuses frozen semantic embedding $\mathbf{s}_j = \mathcal{E}_{\mathrm{sem}}(o_j) \in \mathbb{R}^{d_s}$ and LightGCN embedding $\mathbf{e}^{\mathrm{cf}}_j \in \mathbb{R}^{d_q}$ \citep{lightgcn} via availability indicator $\delta_j \in \{0, 1\}$. Warm items drop $\mathbf{e}^{\mathrm{cf}}_j$ during training ($\delta_j = 0$ with probability $p_{\mathrm{drop}}$) while cold items always set $\delta_j = 0$, forming $\mathbf{x}_j = [\mathbf{s}'_j;\ \tilde{\mathbf{e}}^{\mathrm{cf}}_j;\ \delta_j]$ (masked $\mathbf{s}'_j$; $\tilde{\mathbf{e}}^{\mathrm{cf}}_j = \mathbf{e}^{\mathrm{cf}}_j$ if $\delta_j = 1$ else $\mathbf{0}$), matching cold inference.

\textbf{$K$-way cosine soft quantization.} $K$ parallel sub-encoders $\{\mathrm{Enc}^k\}_{k=1}^{K}$ project $\mathbf{x}_j$ into $d_c$-dimensional ($d_c = 256$) subspace features that softly attend over learnable sub-codebooks $\mathcal{C}^k \in \mathbb{R}^{N_e \times d_c}$ with $\ell_2$-normalized cosine logits:
\begin{equation}\label{eq:sccmain}
\begin{adjustbox}{max width=0.88\linewidth}
$\displaystyle \begin{aligned}
\hat{\mathbf{z}}^k_j &= \mathrm{Enc}^k(\mathbf{x}_j), \qquad
\boldsymbol{\pi}^k_j = \mathrm{Softmax}\!\left(\frac{[\mathrm{sim}(\hat{\mathbf{z}}^k_j, \mathbf{c}^k_n)]_{n=1}^{N_e}}{\tau_c}\right), \\
\mathbf{z}^k_j &= \|\hat{\mathbf{z}}^k_j\|_2 \, (\boldsymbol{\pi}^k_j)^\top \tilde{\mathcal{C}}^k, \qquad
\tilde{\mathbf{z}}_j = \tfrac{1}{K}\textstyle\sum_{k=1}^{K} \mathbf{z}^k_j, \quad \bar{\mathbf{z}}_j = \mathrm{norm}(\tilde{\mathbf{z}}_j),
\end{aligned}$
\end{adjustbox}
\end{equation}
where $\mathrm{sim}(\cdot,\cdot)$ denotes cosine similarity, $\mathrm{norm}(\cdot)$ denotes $\ell_2$-normalization, $\tilde{\mathcal{C}}^k$ is row-normalized, and $\tau_c$ is annealed. Continuous soft prototype mixtures mitigate discrete index collapse and remain differentiable for non-zero vectors without straight-through estimation or commitment losses, while cosine logits prevent norm inflation from saturating the softmax. This yields the token sequence $\mathbf{Z}_j = [\mathbf{z}^1_j; \dots; \mathbf{z}^K_j] \in \mathbb{R}^{K \times d_c}$ and normalized pooled code $\bar{\mathbf{z}}_j \in \mathbb{R}^{d_c}$.

\textbf{Cross-modal distillation, cold-path alignment, and caching.} Two decoders reconstruct $\mathbf{s}_j$ and $\mathbf{e}^{\mathrm{cf}}_j$ from the unnormalized pooled code $\tilde{\mathbf{z}}_j$ with marginal entropy $\mathcal{L}_{\mathrm{ent}}$; dropped warm items ($\delta_j = 0$) still reconstruct $\mathbf{e}^{\mathrm{cf}}_j$, distilling collaborative priors into the text-only path. Before freezing SCC, Stage~1 applies two LLM-free refinements: in-batch InfoNCE aligning $\bar{\mathbf{z}}_j$ with next-item proximity, and a zero-initialized residual adapter on $\mathbf{s}_j$ aligning the $\delta_j = 0$ path to $\delta_j = 1$. At caching time, warm items ($\mathbb{1}^{\mathrm{cf}}_j = 1$) blend both paths by interaction count $n_j$ via $\gamma_j = n_j / (n_j + k_w)$ ($k_w = 2$), while cold items ($\mathbb{1}^{\mathrm{cf}}_j = 0$) use the adapted semantic path directly (train-only LightGCN with warm-started test re-caching; App.~\ref{app:scc}).

\textbf{Dual role of written codes.} With SCC frozen, a mapper $\phi_{\mathrm{in}}$ (with LayerNorm $\mathrm{LN}$) and route embeddings $\{\mathbf{w}_k\}$ project $\mathbf{Z}_j$ into the LLM input space:
\begin{equation}\label{eq:inject}
\begin{adjustbox}{max width=0.88\linewidth}
$\displaystyle \mathbf{X}_j = \left[\phi_{\mathrm{in}}(\mathrm{LN}(\mathbf{z}^1_j)) + \mathbf{w}_1; \dots; \phi_{\mathrm{in}}(\mathrm{LN}(\mathbf{z}^K_j)) + \mathbf{w}_K\right] \in \mathbb{R}^{K \times d}.$
\end{adjustbox}
\end{equation}
Thus $\mathbf{X}_j$ compresses each item from hundreds of text tokens to $K = 4$ continuous tokens for RMU (with $\bar{\mathbf{x}}_j = \mathrm{norm}(\frac{1}{K}\sum_k \mathbf{X}_{j,k}) \in \mathbb{R}^d$ shared on the candidate side), while $\bar{\mathbf{z}}_j$ forms a shared metric-space index for backbone-free lookup (Section~\ref{sec:read}).

\subsection{Memory Update: Recurrent Memory Update (RMU)}\label{sec:rmu}

RMU preserves LLM-controlled memory consolidation while removing token generation. History is grouped into blocks of $W$ items, $\mathbf{X}^{(t)} = [\mathbf{X}_{v_{(t-1)W+1}}; \dots; \mathbf{X}_{v_{tW}}] \in \mathbb{R}^{KW \times d}$. Appending $M$ learnable memory slot tokens $\mathbf{P} \in \mathbb{R}^{M \times d}$, the last-layer hidden states at the slot positions $\mathcal{I}_{\mathrm{p}}$ form the updated state:
\begin{equation}\label{eq:update}
\begin{adjustbox}{max width=0.88\linewidth}
$\displaystyle \begin{aligned}
\mathbf{m}^t &= f_{\theta_0 + \Delta\theta}\!\left(\left[\mathbf{E}(\mathbf{m}^{t-1});\ \mathbf{X}^{(t)};\ \mathbf{P}\right]\right)_{\mathcal{I}_{\mathrm{p}}} \in \mathbb{R}^{M \times d}, \\
\mathbf{E}(\mathbf{m}) &= \phi_{\mathrm{mem}}(\mathrm{LN}(\mathbf{m})),
\end{aligned}$
\end{adjustbox}
\end{equation}
starting from learnable $\mathbf{m}^0$, where $\phi_{\mathrm{mem}}$ maps hidden states back to the input embedding scale. The prefix $[\mathbf{E}(\mathbf{m}^{t-1}); \mathbf{X}^{(t)}]$ uses causal attention, while $\mathbf{P}$ attends to all preceding positions and bidirectionally to itself; items after the last full block form the uncompressed tail $\mathcal{T}_u$. Each update overwrites the state in one fixed-length pass of $2M + KW$ positions without decoding and without $Q$, so the memory is maintained incrementally as interactions arrive and reused across requests.

\subsection{Memory Reading: Anchored Memory Reading}\label{sec:read}

Reading from a fixed-size latent state needs to support both instruction-conditioned preference reasoning and fine-grained matching over dispersed histories. At request time, LaMR runs one bounded-length forward pass over
\begin{equation}\label{eq:read}
\begin{adjustbox}{max width=0.88\linewidth}
$\displaystyle \mathbf{S}^{\mathrm{rd}} = \left[\mathbf{E}(\mathbf{m}_u);\ \mathbf{X}_{\mathcal{T}_u};\ \mathrm{Emb}(P_{\mathrm{next}});\ \mathrm{Emb}(Q);\ \mathbf{e}_{\mathrm{next}}\right],$
\end{adjustbox}
\end{equation}
where $\mathbf{X}_{\mathcal{T}_u} = [\mathbf{X}_{v_{TW+1}}; \dots; \mathbf{X}_{v_J}] \in \mathbb{R}^{K|\mathcal{T}_u| \times d}$ concatenates projected Eq.~\eqref{eq:inject} tokens, $P_{\mathrm{next}}$ is a fixed prompt, and $\mathbf{e}_{\mathrm{next}}$ is a learnable readout token. Since $0 \le |\mathcal{T}_u| \le W - 1$, input length $M + K|\mathcal{T}_u| + |P_{\mathrm{next}}| + |Q| + 1$ is bounded independently of $J$ for a fixed $|Q|$ budget. Using $\phi_{\mathrm{out}}\!:\!\mathbb{R}^d\!\to\!\mathbb{R}^d$, $\hat{\mathbf{x}}_u = \mathrm{norm}(\phi_{\mathrm{out}}(\mathrm{LN}(\mathbf{h}_{\mathrm{next}}))) \in \mathbb{R}^d$ scores candidates via $r_a = \hat{\mathbf{x}}_u^\top \bar{\mathbf{x}}_a$.

To counteract fixed-capacity readout dilution when a single vector averages multifaceted interests, we anchor $r_a$ with a backbone-free code-space retrieval score over SCC codes $\mathcal{H}_u$:
\begin{equation}\label{eq:retrieval}
\begin{adjustbox}{max width=0.88\linewidth}
$\displaystyle \begin{aligned}
s_a &= \lambda\,\mathrm{sim}(\mathbf{c}_u, \bar{\mathbf{z}}_a) + (1 - \lambda)\max_{1 \le i \le J}\mathrm{sim}(\bar{\mathbf{z}}_{v_i}, \bar{\mathbf{z}}_a), \\
\ell_a &= r_a + \alpha\, s_a,
\end{aligned}$
\end{adjustbox}
\end{equation}
where $\mathbf{c}_u = \mathrm{norm}\!\left(\sum_{i=1}^{J}\bar{\mathbf{z}}_{v_i}\right)$ sums over history positions (retaining repeat counts), $\lambda = 0.3$, and $\alpha$ is learnable. This cleanly divides labor over SCC's dual outputs: the LLM side operates strictly on the fixed 64\,KB state $\mathbf{m}_u$ (plus $\mathcal{T}_u, Q$) for preference dynamics and instruction reasoning, while backbone-free $s_a$ performs exact lookup over history IDs and static codes $\bar{\mathbf{z}}_j$ without LLM tokens.

\subsection{Training and Serving}\label{sec:opt}

\textbf{Stage 2a (code--language alignment).} Before memory training, we freeze $\theta_0$ and briefly train $\phi_{\mathrm{in}}$, $\{\mathbf{w}_k\}$, and LoRA to generate each item's title and short fields from $\mathbf{X}_j$ under standard language-modeling (LM) loss \citep{lcrec}, aligning SCC tokens (including cold items) to the LLM.

\textbf{Stage 2b (chain-wise next-item prediction).} Because RMU is differentiable and a RecAgent observes the next item at every step, we train with dense supervision rather than terminal RL. For each training window $(v_b, \dots, v_{b+n-1})$ (1-based start $b$, length $n$), we unroll one chain via Eq.~\eqref{eq:update}, sample up to $N_q = 60$ prefix lengths $p$ (target $v_{b+p}$ in the supervision tail) for uninstructed prediction from $(\mathbf{m}^{\lfloor p/W \rfloor}, \text{tail})$, and when $b + n - 1 < |\mathcal{H}^{\mathrm{tr}}_u|$ add one post-window question for $v_{b+n}$ (with instruction if available). Each question $q \in \mathcal{P}$ has prefix $\mathcal{H}_q$, optional $Q_q$, and target $y_q \in \mathcal{V}$:
\begin{equation}\label{eq:next}
\begin{adjustbox}{max width=0.88\linewidth}
$\displaystyle \mathcal{L}_{\mathrm{next}} = -\frac{1}{|\mathcal{P}|} \sum_{q \in \mathcal{P}} \log \frac{\exp\!\left((\hat{\mathbf{x}}_q^\top \bar{\mathbf{x}}_{y_q} + \alpha s_{q, y_q}) / \tau\right)}{\sum_{a \in \mathcal{V}} \exp\!\left((\hat{\mathbf{x}}_q^\top \bar{\mathbf{x}}_a + \alpha s_{q,a}) / \tau\right)},$
\end{adjustbox}
\end{equation}
where $s_{q,a}$ is Eq.~\eqref{eq:retrieval}'s anchor over $\mathcal{H}_q$. Detaching $\mathbf{m}^{t-1}$ via stop-gradient every $L_{\mathrm{bp}} = 4$ blocks bounds memory; gradients flow through the shared reader into $\mathbf{m}^{\lfloor |\mathcal{H}_q|/W \rfloor}$ and back up to $L_{\mathrm{bp}}$ blocks within its segment, supervising sampled states at no extra update cost (Appendices~\ref{app:train}--\ref{app:hparams}).

\textbf{Serving.} Each user stores $\mathbf{m}_u$ (64 KB on Qwen3-8B, vs.\ $\approx$18 MB for a full-history code prefix key--value (KV) cache at median Goodreads length), tail $\mathcal{T}_u$, and history IDs ($\approx$400 bytes for 100 IDs). Every $W$ interactions trigger one $2M + KW$ update; each request runs one bounded-length pass (Eq.~\eqref{eq:read}) plus $O(J|\mathcal{A}|d_c)$ sub-ms scoring (Eq.~\eqref{eq:retrieval}).

	\section{Experiments}

We evaluate LaMR end-to-end and then analyze its four-stage memory pipeline: writing (SCC), updating cost (RMU), reading, and training.

\subsection{Experimental Setup}

\textbf{Datasets and protocol.} We evaluate on three InstructRec domains \citep{instructrec} (all $>$11k history text tokens/user, testing complementary regimes): Goodreads (11,734 users, $|\mathcal{V}| = 57.4\text{k}$, median/p90 31/105, 13.4k tok, 4.1\% cold; long-sequence collaboration), Books (7,377, 141.4k, 15/47, 14.5k tok, 73.2\% cold; cold start), and Yelp (2,950, 31.6k, 15/36, 11.4k tok, 44.5\% cold; local transfer). We use leave-one-out ranking (1 positive vs.\ 9 popularity-matched negatives) with official test instructions and report HitRate (H@1 primary, H@3, H@5) and Normalized Discounted Cumulative Gain (NDCG; N@3, N@5; paired $t$-test). Matching InstructRec's review-grounded protocol, training/validation instructions are synthesized offline from training reviews and personas (exact-title filtered) and shared by all fine-tuned models (App.~\ref{app:train}--\ref{app:data}).

\textbf{Baselines and implementation.} External baselines span four families: ID models (Popularity [Pop], LightGCN \citep{lightgcn}, SASRec \citep{sasrec}, BERT4Rec \citep{bert4rec}), training-free text retrieval (BM25, Qwen3-Embedding-0.6B), three Qwen3-8B LLMs (Vanilla LLM: 15 titles; Full-text LLM: $\le$32k; title-only LoRA supervised fine-tuning [SFT] TALLRec \citep{tallrec}: 10 titles), and four text-memory agents (iAgent, i$^2$Agent, MemRec, ReMem base/Group Relative Policy Optimization [GRPO] \citep{iagent,memrec,remem}) on MemRec's public 1,000-user sample per domain (Appendix~\ref{app:baselines}). LaMR uses frozen Qwen3-8B \citep{qwen3} with LoRA ($r = 16$), $K = 4$, $M = 8$, $W = 3$ on one H20 (bf16).

\subsection{Overall Performance}

Table~\ref{tab:main} reports overall performance across all three domains. LaMR ranks first on every metric in every domain ($p < 10^{-4}$ over all external baselines). Over the Full-text LLM on the same backbone, LaMR raises H@1 by 60.1\% on Books, 33.6\% on Yelp, and 143.4\% on Goodreads. Over LoRA-tuned TALLRec, LaMR gains $+$0.0316 on Books, $+$0.1933 ($+$54.2\%) on Goodreads, and $+$0.1719 ($+$37.9\%) on Yelp, as title-only 10-item SFT misses collaborative signals and long histories. On the 1,000-user sample, LaMR$^{\ddagger}$ beats the strongest agent (MemRec) by $+$0.204 on Books and $+$0.128 on Yelp, and reaches 2.4$\times$ every text-memory agent on Goodreads (0.5360 vs.\ $\le$0.2230). Under a 2.8 / 7.0 / 4.0 GPU-h GRPO budget (320 users, 10 rounds), ReMem (GRPO)$^{\ddagger}$ barely moves over base ReMem (0.329 / 0.213 / 0.318 vs.\ 0.321 / 0.223 / 0.305), whereas scaling multi-turn text rollouts to LaMR's 128k Goodreads training windows would exceed 2,800 GPU-h, highlighting the practical compute and sparse-reward bottleneck of multi-turn text-memory RL.

\begin{table*}[!t]
\centering
\scriptsize
\renewcommand{\arraystretch}{0.88}
\setlength{\tabcolsep}{3.0pt}
\begin{adjustbox}{max width=\textwidth}
\begin{tabular}{l*{15}{c}}
\toprule
\multirow{2}{*}{Method} & \multicolumn{5}{c}{Books} & \multicolumn{5}{c}{Goodreads} & \multicolumn{5}{c}{Yelp} \\
\cmidrule(lr){2-6}\cmidrule(lr){7-11}\cmidrule(lr){12-16}
 & H@1 & H@3 & N@3 & H@5 & N@5 & H@1 & H@3 & N@3 & H@5 & N@5 & H@1 & H@3 & N@3 & H@5 & N@5 \\
\midrule
\multicolumn{16}{@{}l}{\itshape ID-based Models} \\
Pop & 0.1064 & 0.3116 & 0.2226 & 0.5112 & 0.3042 & 0.1506 & 0.3873 & 0.2850 & 0.5815 & 0.3645 & 0.1132 & 0.3281 & 0.2347 & 0.5451 & 0.3239 \\
LightGCN & 0.1795 & 0.4085 & 0.3099 & 0.5916 & 0.3848 & 0.4385 & 0.7296 & 0.6081 & 0.8687 & 0.6654 & 0.2594 & 0.5562 & 0.4298 & 0.7297 & 0.5010 \\
SASRec & 0.1905 & 0.3976 & 0.3085 & 0.5844 & 0.3849 & \underline{0.4535} & \underline{0.7446} & \underline{0.6223} & \underline{0.8732} & \underline{0.6754} & 0.2288 & 0.5132 & 0.3927 & 0.7078 & 0.4729 \\
BERT4Rec & 0.1933 & 0.4103 & 0.3170 & 0.5928 & 0.3917 & 0.4357 & 0.7360 & 0.6100 & 0.8706 & 0.6656 & 0.2200 & 0.5058 & 0.3841 & 0.7081 & 0.4674 \\
\addlinespace[1.5pt]
\multicolumn{16}{@{}l}{\itshape Text Retrieval} \\
BM25 (instr.) & 0.2441 & 0.4064 & 0.3371 & 0.5532 & 0.3970 & 0.1465 & 0.3621 & 0.2692 & 0.5469 & 0.3449 & 0.2227 & 0.4522 & 0.3540 & 0.6220 & 0.4235 \\
Dense (instr.) & 0.4463 & 0.6587 & 0.5687 & 0.8015 & 0.6273 & 0.1985 & 0.4268 & 0.3285 & 0.6072 & 0.4022 & 0.3705 & 0.5942 & 0.4997 & 0.7468 & 0.5624 \\
Dense (hist.) & 0.4378 & 0.6625 & 0.5681 & 0.7931 & 0.6217 & 0.2329 & 0.4888 & 0.3796 & 0.6732 & 0.4551 & 0.4305 & \underline{0.7658} & 0.6257 & \underline{0.8993} & 0.6809 \\
Dense (instr. + hist.) & 0.5073 & 0.7609 & 0.6545 & 0.8808 & 0.7041 & 0.2370 & 0.5011 & 0.3886 & 0.6881 & 0.4653 & \underline{0.4881} & 0.7458 & \underline{0.6378} & 0.8763 & \underline{0.6915} \\
\addlinespace[1.5pt]
\multicolumn{16}{@{}l}{\itshape Memory-free LLMs} \\
Vanilla LLM & 0.4692 & 0.6691 & 0.5846 & 0.7830 & 0.6313 & 0.2217 & 0.4740 & 0.3674 & 0.6501 & 0.4396 & 0.4156 & 0.6431 & 0.5478 & 0.7725 & 0.6010 \\
Full-text LLM & 0.4475 & 0.6480 & 0.5628 & 0.7652 & 0.6109 & 0.2259 & 0.4565 & 0.3580 & 0.6435 & 0.4345 & 0.4685 & 0.6712 & 0.5865 & 0.7966 & 0.6379 \\
TALLRec & \underline{0.6848} & \underline{0.8799} & \underline{0.7984} & \underline{0.9488} & \underline{0.8267} & 0.3565 & 0.6008 & 0.4973 & 0.7587 & 0.5623 & 0.4539 & 0.6888 & 0.5908 & 0.8251 & 0.6470 \\
\addlinespace[1.5pt]
\multicolumn{16}{@{}l}{\itshape Memory-based Agents} \\
iAgent$^{\ddagger}$ & 0.4100 & 0.5840 & 0.5101 & 0.7150 & 0.5639 & 0.1730 & 0.3910 & 0.2969 & 0.5940 & 0.3804 & 0.3730 & 0.5870 & 0.4965 & 0.7300 & 0.5553 \\
i\textsuperscript{2}Agent$^{\ddagger}$ & 0.4480 & 0.6250 & 0.5496 & 0.7380 & 0.5959 & 0.2170 & \underline{0.4680} & \underline{0.3607} & \underline{0.6650} & \underline{0.4420} & 0.3560 & 0.5650 & 0.4767 & 0.7120 & 0.5371 \\
MemRec$^{\ddagger}$ & \underline{0.5160} & \underline{0.6950} & \underline{0.6198} & \underline{0.7970} & \underline{0.6619} & 0.1890 & 0.4300 & 0.3277 & 0.6160 & 0.4040 & \underline{0.5290} & \underline{0.7560} & \underline{0.6606} & \underline{0.8450} & \underline{0.6971} \\
ReMem$^{\ddagger}$ & 0.3210 & 0.4590 & 0.4006 & 0.5720 & 0.4467 & \underline{0.2230} & 0.4340 & 0.3416 & 0.5990 & 0.4100 & 0.3050 & 0.5260 & 0.4333 & 0.6710 & 0.4927 \\
ReMem (GRPO)$^{\ddagger}$ & 0.3290 & 0.4690 & 0.4092 & 0.5930 & 0.4601 & 0.2130 & 0.4430 & 0.3442 & 0.6030 & 0.4101 & 0.3180 & 0.5430 & 0.4466 & 0.6790 & 0.5022 \\
\addlinespace[1.5pt]
\multicolumn{16}{@{}l}{\itshape Ours} \\
\textbf{LaMR (RMU)} & \textbf{0.7164} & \textbf{0.9010} & \textbf{0.8250} & \textbf{0.9588} & \textbf{0.8490} & \textbf{0.5498} & \textbf{0.8157} & \textbf{0.7056} & \textbf{0.9187} & \textbf{0.7482} & \textbf{0.6258} & \textbf{0.8997} & \textbf{0.7873} & \textbf{0.9681} & \textbf{0.8158} \\
\textbf{LaMR (RMU)}$^{\ddagger}$ & \textbf{0.7200} & \textbf{0.9060} & \textbf{0.8300} & \textbf{0.9650} & \textbf{0.8546} & \textbf{0.5360} & \textbf{0.8190} & \textbf{0.7015} & \textbf{0.9320} & \textbf{0.7485} & \textbf{0.6570} & \textbf{0.9110} & \textbf{0.8070} & \textbf{0.9710} & \textbf{0.8323} \\
\bottomrule
\end{tabular}
\end{adjustbox}
\caption{Overall test performance (1 positive vs.\ 9 popularity-matched negatives). All LLM methods use Qwen3-8B. \textbf{Bold}/\underline{underline} mark best/second-best within the same user set: all test users, or $^{\ddagger}$ MemRec's public 1,000-user sample. Architectural ablations are in Table~\ref{tab:t3}.}
\label{tab:main}
\end{table*}

\subsection{Memory Writing}

To isolate SCC writing quality before LLM reading, we probe frozen semantic, LightGCN, and Stage-1 SCC embeddings under identical parameter-free scorers: Centroid (Cent.)\ and Top-1 (Table~\ref{tab:probe}). The two modalities fail in complementary ways: LightGCN excels on dense Goodreads but falls to random (0.100) on cold items, whereas semantics cover cold items yet lag on Goodreads. SCC beats both across all domains and probes (Top-1: 0.6035 / 0.5072 / 0.5264 vs.\ $\le$0.5346 / 0.4256 / 0.3980), including text-only cold targets ($+$0.0590 / $+$0.2213 / $+$0.1538 over semantics; higher cold scores on Goodreads/Yelp reflect more distinct long-tail negatives under popularity matching). On Goodreads (4.1\% cold), semantic-only SCC reaches 0.4082 Top-1 (0.5532 cold), showing joint collaborative addressing adds $+$0.0990 overall ($+$0.0355 cold). Crucially, Stage-2 RMU and anchored reading add a further $+$0.1129 (Books), $+$0.0426 (Goodreads), and $+$0.0994 (Yelp) over SCC Top-1 (Table~\ref{tab:main}).

\subsection{Memory Update Cost}\label{sec:efficiency}

Table~\ref{tab:t2} compares Goodreads accuracy and per-request cost across paradigms. While leading in H@1 (0.5498 vs.\ 0.3565 for TALLRec and $\le$0.2259 for other LLMs/agents), LaMR generates zero tokens and takes 0.017 GPU-s/req.\ under steady-state incremental serving (0.0129 read + 0.0039 amortized update; one-time cold-history build $\approx$0.21 GPU-s), which is 8.4$\times$ below TALLRec, 47--906$\times$ below base text-memory agents (715--15,301 tokens/req.; 1,247$\times$ below GRPO), and 112$\times$ below Full-text LLM. Because RMU's 64 KB state is request-independent, each block is compressed once as interactions arrive (42 ms, off the request path) and reused; under the same dual-tower scorer (Table~\ref{tab:t3}(a)), RMU stays 53.3$\times$ faster than 4k raw text (0.906 GPU-s/req.) and 2.4$\times$ faster than full $4J$ SCC codes (0.040 GPU-s/req.).

\begin{table}[!t]
\centering
\scriptsize
\renewcommand{\arraystretch}{0.92}
\setlength{\tabcolsep}{3.2pt}
\begin{adjustbox}{max width=\linewidth}
\begin{tabular}{l*{6}{c}}
\toprule
\multirow{2}{*}{Representation} & \multicolumn{2}{c}{Books} & \multicolumn{2}{c}{Goodreads} & \multicolumn{2}{c}{Yelp} \\
\cmidrule(lr){2-3}\cmidrule(lr){4-5}\cmidrule(lr){6-7}
 & All & Cold & All & Cold & All & Cold \\
\midrule
\multicolumn{7}{@{}l}{\itshape History summarized by Cent.} \\
\quad Semantic only & \underline{0.4378} & \underline{0.4235} & 0.2329 & \underline{0.3027} & \underline{0.4305} & \underline{0.4684} \\
\quad Collaborative only & 0.2010 & 0.0976 & \underline{0.3837} & 0.0939 & 0.2654 & 0.1005 \\
\quad SCC (both) & \textbf{0.5424} & \textbf{0.5189} & \textbf{0.4673} & \textbf{0.5115} & \textbf{0.5366} & \textbf{0.5727} \\
\addlinespace[2pt]
\multicolumn{7}{@{}l}{\itshape History summarized by Top-1} \\
\quad Semantic only & \underline{0.5346} & \underline{0.5139} & 0.3439 & \underline{0.3674} & \underline{0.3980} & \underline{0.4212} \\
\quad Collaborative only & 0.2258 & 0.0992 & \underline{0.4256} & 0.1106 & 0.2736 & 0.1013 \\
\quad SCC (both) & \textbf{0.6035} & \textbf{0.5729} & \textbf{0.5072} & \textbf{0.5887} & \textbf{0.5264} & \textbf{0.5750} \\
\bottomrule
\end{tabular}
\end{adjustbox}
\caption{Parameter-free representation probing (Test H@1, no LLM/reader training) on all and cold targets (zero training interactions). Collaborative only uses LightGCN item embeddings ($\approx$0.100 random on cold items). \textbf{Bold}/\underline{underline}: best/second-best per group.}
\label{tab:probe}
\end{table}

\begin{figure*}[!t]
\centering
\includegraphics[width=0.81\textwidth]{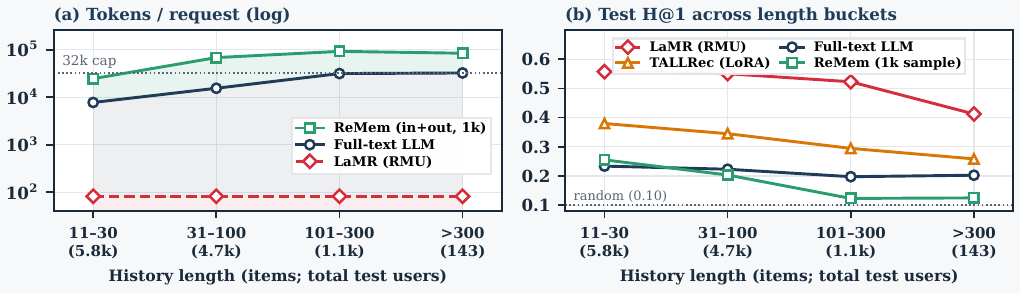}
\caption{Goodreads scaling across length buckets (parentheses: full test users; ReMem uses 1k sample, $n = 513/398/73/16$). (a) Tokens/request (log): incremental LaMR stays flat at 82 tokens. (b) Test H@1: LaMR leads every bucket at constant compute.}
\label{fig:cost}
\end{figure*}

\begin{table*}[!t]
\centering
\scriptsize
\renewcommand{\arraystretch}{0.82}
\setlength{\tabcolsep}{3.4pt}
\begin{adjustbox}{max width=\textwidth}
\begin{tabular}{lccccccc}
\toprule
Method & History form & Goodreads H@1 & LLM calls / req. & Input tok / req. & Output tok / req. & GPU-s / req. & Latency (23 $\to$ 462) \\
\midrule
Full-text LLM & full text ($\le$ 32k) & 0.2259 & 1 & 13,388 & \underline{13} & 1.90 & 1.2 $\to$ 5.8 s \\
TALLRec & titles ($\le$ 10), LoRA & \underline{0.3565} & 1+10 (KV) & \underline{257} & \textbf{0} & \underline{0.142} & \underline{139.6 $\to$ 139.2 ms} \\
iAgent & text (title + 200 chars) & 0.1730$^{\ddagger}$ & 2.0 & 4,021 & 715 & 0.80 & 8.7 $\to$ 11.7 s \\
i$^2$Agent & text ($\le$ 15 items) & 0.2170$^{\ddagger}$ & 5.0 & 6,630 & 1,550 & 1.33 & 19.7 $\to$ 18.8 s \\
MemRec & text memory graph & 0.1890$^{\ddagger}$ & 3.6 & 4,915 & 3,262 & 3.13 & 62 $\to$ 61 s \\
ReMem & text memory, every 3 ($\le$ 50) & 0.2230$^{\ddagger}$ & 12.3 & 32,717 & 15,301 & 15.4 & 72 $\to$ 543 s \\
ReMem (GRPO)$^{\ddagger}$ & text memory, every 3 ($\le$ 50) & 0.2130$^{\ddagger}$ & 12.3 & 32,813 & 15,398 & 21.2 & 84.2 $\to$ 323.9 s \\
\textbf{LaMR (RMU)} & latent memory, $M = 8$ & \textbf{0.5498} (0.5360$^{\ddagger}$) & 1 read; 1 upd./$W{=}3$ & \textbf{82} (72.7+9.3) & \textbf{0} & \textbf{0.017} & \textbf{43.0 $\to$ 43.3 ms} \\
\bottomrule
\end{tabular}
\end{adjustbox}
\caption{Goodreads accuracy and per-request inference cost on one H20 (Qwen3-8B, bf16; $^{\ddagger}$1,000-user sample). Latency is single-request median wall-clock time at shortest/longest bucket medians ($\approx$23 $\to$ 462 items, $n{=}10$/bucket; MemRec excludes one-time graph loading; ReMem GRPO $>300$ mean is 458.7 s). LaMR reports steady-state incremental cost (72.7 read + 9.3 update tok, $(2M{+}KW)/W{=}28/3$, 64 KB state; cold build $\approx$0.21 GPU-s) and read latency (off-path update 42 ms); baselines run full per-request workflows. \textbf{Bold}/\underline{underline}: best/second-best.}
\label{tab:t2}
\end{table*}

Figure~\ref{fig:cost} tracks Goodreads tokens and H@1 across four length buckets: ReMem scales to 92.6k tokens under its 50-item cap and Full-text LLM saturates 32k, while LaMR stays flat at 82 tokens/req.\ and leads every bucket (all methods dip at $>300$ with higher dispersion and $n = 143$, yet LaMR still holds $+$0.15 over TALLRec). Single-request latency (batch 1, one H20) stays flat at 43.0 $\to$ 43.3\,ms across shortest- to longest-bucket medians ($\approx$23 $\to$ 462 items), vs.\ 1.2 $\to$ 5.8\,s (134$\times$ slower) for Full-text LLM and 72 $\to$ 543\,s ($>12{,}500\times$ slower) for ReMem. Goodreads training takes $\approx$37 GPU-h for Stage~2b (Stage~1+2a $<$1.5 h).

\subsection{Training, Reading, and Ablations}\label{sec:reading_exp}

\begin{table*}[!t]
\centering
\scriptsize
\renewcommand{\arraystretch}{0.82}
\setlength{\tabcolsep}{4.0pt}
\begin{adjustbox}{max width=\textwidth}
\begin{tabular}{lcccccc}
\toprule
\multicolumn{7}{@{}l}{\itshape (a) Memory-form ablation (full training set; identical Qwen3-8B LoRA, SCC candidate encoding, and retrieval-anchor formulation)} \\
\midrule
Variant & Books H@1 & Goodreads H@1 & Yelp H@1 & Avg.\ H@1 & Goodreads GPU-s / req. & Latency (23 $\to$ 462) \\
\midrule
\textbf{LaMR (RMU, $M = 8$, 64 KB)} & 0.7164 & \textbf{0.5498} & 0.6258 & 0.6307 & \textbf{0.017 (1.0$\times$)} & \textbf{43.0 $\to$ 43.3 ms} \\
LaMR w/ full SCC codes ($4J$ tok, no RMU) & \textbf{0.7217} & 0.5448 & \textbf{0.6298} & \textbf{0.6321} & 0.040 (2.4$\times$) & 51.4 $\to$ 266.4 ms \\
LaMR w/ raw text history ($\le$ 4k)$^{\dagger}$ & 0.6827 & 0.5044 & 0.6217 & 0.6029 & 0.906 (53.3$\times$) & 915.1 $\to$ 891.5 ms \\
\midrule
\multicolumn{7}{@{}l}{\itshape (b) Training and reading ablations (Goodreads, base dual-reconstruction Stage-1 codebook, 3,000-user Stage-2b subset, all 11,734 test users)} \\
\midrule
Variant & \multicolumn{3}{l}{Component ablated} & Test H@1 & \multicolumn{2}{c}{$\Delta$ vs.\ LaMR [95\% CI]} \\
\midrule
\textbf{LaMR (RMU)} & \multicolumn{3}{l}{None (full model: $L_{\mathrm{bp}} = 4$, dense, $Q$, $\alpha \cdot s_a$)} & \textbf{0.5211} & \multicolumn{2}{c}{--} \\
w/o multi-block BPTT & \multicolumn{3}{l}{Truncate gradient before each update ($L_{\mathrm{bp}} = 1$)} & 0.5130 & \multicolumn{2}{c}{$-$0.008 [$-$0.015, $-$0.001]} \\
w/o instruction & \multicolumn{3}{l}{Remove user instruction $Q$ at train and test} & 0.5093 & \multicolumn{2}{c}{$-$0.012 [$-$0.021, $-$0.002]} \\
w/o RMU (from scratch) & \multicolumn{3}{l}{Remove RMU slots $\mathbf{m}_u$ (keep $\mathcal{T}_u$, $Q$, $\alpha \cdot s_a$)} & 0.5037 & \multicolumn{2}{c}{$-$0.017 [$-$0.025, $-$0.010]} \\
w/o dense supervision & \multicolumn{3}{l}{Supervise only end-of-window position} & 0.4986 & \multicolumn{2}{c}{$-$0.023 [$-$0.031, $-$0.015]} \\
w/o retrieval anchor & \multicolumn{3}{l}{Remove backbone-free score $\alpha \cdot s_a$} & 0.4344 & \multicolumn{2}{c}{$-$0.087 [$-$0.096, $-$0.078]} \\
\bottomrule
\end{tabular}
\end{adjustbox}
\caption{Ablation study of LaMR. (a) RMU (64 KB) vs.\ all $4J$ SCC codes (18 MB median prefix KV cache) vs.\ raw text ($\le$4k; 8k out-of-memory [OOM]). $^{\dagger}$In 4k raw text, both length groups saturate the 4k cap ($\approx$900 ms). (b) Controlled Stage-2b ablations trained from scratch on the 3,000-user subset with the fixed base dual-reconstruction Stage-1 codebook; all drops are significant ($p < 0.05$ for $L_{\mathrm{bp}} = 1$ and w/o $Q$; $p < 10^{-4}$ others; CI: confidence interval).}
\label{tab:t3}
\end{table*}

Table~\ref{tab:t3} separates SCC, RMU, chain-wise training, and anchored reading.

\textbf{Memory-form ladder (Table~\ref{tab:t3}(a)).} Inside the identical fine-tuned Qwen3-8B reader (same LoRA, SCC candidates, and $\alpha \cdot s_a$), replacing raw text ($\le$4k; 8k OOMs at 94.5 GB) with all $4J$ SCC codes eliminates truncation ($+$0.0390 Books, $+$0.0404 Goodreads) and cuts cost 22.7$\times$. Adding RMU surpasses full-code reading on long-history Goodreads ($+$0.0050) and stays within 0.0014 on average (0.6307 vs.\ 0.6321), while cutting latency from 51.4 $\to$ 266.4\,ms to flat 43.0 $\to$ 43.3\,ms (6.1$\times$ faster at 462 items) and shrinking state 279$\times$ ($\approx$18 MB $\to$ 64 KB). Relative to 4k raw text, LaMR wins on every domain ($+$0.0278 avg.) at 53.3$\times$ lower cost and 21$\times$ lower latency.

\textbf{Training and reading ablations (Table~\ref{tab:t3}(b)).} On the 3,000-user Goodreads subset (base dual-reconstruction codebook, LaMR = 0.5211), every component yields a significant gain: truncating gradients at every update ($L_{\mathrm{bp}} = 1$) drops H@1 by $-$0.008 ($p < 0.05$); removing $Q$ drops $-$0.012 ($p < 0.05$, modest as Goodreads is collaboration-dominated, 0.1985 Dense-instr.\ H@1, whereas Books/Yelp rely heavily on $Q$ below); retraining \texttt{w/o RMU} (keeping $\mathcal{T}_u, Q, \alpha \cdot s_a$) drops $-$0.017 ($t = -4.85$, $p < 10^{-4}$); supervising only the final position drops $-$0.023 ($p < 10^{-4}$); and removing the retrieval anchor drops $-$0.087 (to 0.4344, still $+$0.078 above TALLRec despite 3k-user training), confirming the division of labor between code lookup ($s_a$) and latent-memory instruction reasoning ($\mathbf{m}_u, Q$). Varying $M \in \{4, 16\}$ or $W \in \{1, 6\}$ lowers H@1 by 0.011--0.028 (Appendix~\ref{app:hparams}).

\textbf{Test-time counterfactuals.} Swapping each user's instruction without retraining drops H@1 by $-$0.295 on Books, $-$0.125 on Goodreads, and $-$0.192 on Yelp (changing 48.2\%--55.4\% of top-1 picks, all $p < 10^{-4}$). Resetting $\mathbf{m}_u \to \mathbf{m}^0$ at test time (keeping $\mathcal{T}_u, Q, s_a$) drops long-history Goodreads H@1 by $-$0.059 ($t = -15.77$, $p < 10^{-4}$; standalone $r_a$: $-$0.127), deepening monotonically across history lengths from $-$0.050 (16--30) to $-$0.061 (31--100) and $-$0.080 ($>$100). On shorter Books (median 15), H@1 drops $-$0.012 ($p < 10^{-4}$; $-$0.021 at $>$100) and $r_a$ drops $-$0.039 ($-$0.038 $\to$ $-$0.047 $\to$ $-$0.060 from $\le$15 to $>$100, $p < 0.01$); on Yelp (median 15, p90 36), the aggregate shift is negligible ($+$0.001 / $-$0.008 $r_a$) and turns negative only at $>$100 ($-$0.037 / $-$0.074 $r_a$, $n = 27$), confirming RMU activates proportionally to long histories.

	\section{Related Work}

\textbf{LLM Recommendation and Item Tokenization.}
LLMs support recommendation via instruction/LoRA tuning \citep{recsurvey,tallrec,instructrec}, reinforced reasoning \citep{rerec,recbench}, knowledge-graph retrieval \citep{kgrag}, and distillation \citep{c2kd}. CoLLM, LLaRA, and BinLLM inject collaborative embeddings into LLM inputs \citep{collm,llara,binllm}, and ReLLa retrieves relevant behaviors for long sequences \citep{rella}, while efficient ID sequential models \citep{hstu,ssd4rec} cannot follow instructions. Parallel tokenization work uses residual or product quantization \citep{tiger,lcrec,vqrec}, masked collaborative quantization \citep{tokenrec,ccfrec}, or continuous tokens \citep{dgrec}. SCC similarly outputs continuous tokens, jointly addressing text and collaboration via cross-modal distillation in one shared space.

\textbf{Memory of Recommendation Agents.}
Existing RecAgents maintain textual memories via extra LLM calls, including interactive/simulated memory \citep{interecagent,recagent}, collaborative reflection \citep{agentcf}, profile extraction \citep{iagent}, memory graphs \citep{memrec}, hierarchical planners \citep{mars}, and RL text rewrites \citep{remem}, mirroring dialogue agents \citep{mem0,rmm,locomo,mem1,agemem}. CoVeMem adds frozen LightGCN tokens beside a static text profile without LLM updates \citep{covemem} (concurrent 2026 preprints CoVeMem/MARS are not benchmarked). LaMR updates continuous LLM states with fused collaboration, zero decoding, and dense training.

\textbf{Latent Memory and Context Compression.}
RMT, AutoCompressor, Gist, ICAE, PCC, and MemoryLLM compress text into continuous vectors via reconstruction or LM loss \citep{rmt,autocompressor,gist,icae,pcc,memoryllm}. MemGen \citep{memgen} and FlashMem \citep{flashmem} generate single-task latent reasoning tokens, while LPM fits per-user slots via test-time gradient steps \citep{lpm}. LaMR instead writes multimodal items into an incrementally updated user state trained across updates by recommendations.

	\section{Conclusion}

We presented LaMR, maintaining a fixed-size LLM-side continuous user state without text decoding. SCC maps warm/cold items into four multimodal tokens indexing a shared space; RMU folds blocks into a 64 KB state in one pass; anchored reading pairs latent reasoning with SCC lookup; and chain-wise prediction densely trains updates. Across three domains, LaMR outperforms LLMs, TALLRec, agents, and raw-text readers; future work covers active acquisition and interpretability.

\section*{Limitations}

We take the acquisition of item information as given: item texts are available when items arrive, and the agent does not call tools or browse to gather them, so how the memory interacts with information gathering is left open. Our evaluation covers three English-language domains, where the longest histories are about 105 items at the 90th percentile (Goodreads); horizons of thousands of interactions remain to be tested. The latent memory is not human-readable or editable, unlike a text memory, and replacing autoregressive text decoding with a dual-tower readout targets candidate ranking rather than generating free-form explanations or multi-turn conversational replies (which would require pairing LaMR with a generation head). A fixed $M$ may discard rare long-tail evidence, and while the LLM-side memory state is strictly fixed-size (64 KB), the backbone-free retrieval anchor still retains per-user history item IDs (a few hundred bytes per user) and performs code-space similarity scoring outside the LLM (which can use standard approximate nearest-neighbor [ANN] or inverted indexing at larger candidate-pool scales). Training the memory with a label at every step relies on observing which item the user picks next, and truncated back-propagation ($L_{\mathrm{bp}} = 4$) bounds the direct gradient horizon per loss; tasks that give feedback only at the end would need another signal. The test instructions are those released with the benchmark, written by an LLM from each user's review; real user instructions may be shorter or noisier. Furthermore, all experiments evaluate 10-candidate popularity-matched reranking on a single backbone (Qwen3-8B); generalization across model scales and full-catalog retrieval remains to be verified. Finally, in long-horizon production deployments where cold items gradually accumulate interactions, periodically updating collaborative embeddings (LightGCN) and re-caching item codes may introduce representation drift relative to previously compressed user states $\mathbf{m}_u$, requiring periodic state refresh or scheduled retraining.

\section*{Ethical Considerations}

All experiments use publicly released, anonymized interaction benchmarks (InstructRec: Books, Goodreads, and Yelp) under their standard research terms, with no personally identifiable user data collected. Offline training and validation instructions are synthesized solely from existing benchmark reviews and personas for academic evaluation and are filtered to prevent target-title leakage. Because latent user memories are not directly human-readable, production deployments should pair them with user-controlled state deletion and auditing against popularity or demographic biases inherited from interaction logs.

	\bibliography{custom}

@inproceedings{bpr,
    title = "{BPR}: {B}ayesian Personalized Ranking from Implicit Feedback",
    author = "Rendle, Steffen and Freudenthaler, Christoph and Gantner, Zeno and Schmidt-Thieme, Lars",
    booktitle = "Proceedings of the Twenty-Fifth Conference on Uncertainty in Artificial Intelligence",
    year = "2009",
    address = "Montreal, Quebec, Canada",
    publisher = "AUAI Press",
    pages = "452--461"
}

@inproceedings{lightgcn,
    title = "{L}ight{GCN}: Simplifying and Powering Graph Convolution Network for Recommendation",
    author = "He, Xiangnan and Deng, Kuan and Wang, Xiang and Li, Yan and Zhang, Yongdong and Wang, Meng",
    booktitle = "Proceedings of the 43rd International ACM SIGIR Conference on Research and Development in Information Retrieval",
    year = "2020",
    publisher = "Association for Computing Machinery",
    pages = "639--648",
    doi = "10.1145/3397271.3401063"
}

@inproceedings{sasrec,
    title = "Self-Attentive Sequential Recommendation",
    author = "Kang, Wang-Cheng and McAuley, Julian",
    booktitle = "2018 IEEE International Conference on Data Mining (ICDM)",
    year = "2018",
    publisher = "IEEE",
    pages = "197--206",
    doi = "10.1109/ICDM.2018.00035"
}

@inproceedings{bert4rec,
    title = "{BERT4R}ec: Sequential Recommendation with Bidirectional Encoder Representations from Transformer",
    author = "Sun, Fei and Liu, Jun and Wu, Jian and Pei, Changhua and Lin, Xiao and Ou, Wenwu and Jiang, Peng",
    booktitle = "Proceedings of the 28th ACM International Conference on Information and Knowledge Management",
    year = "2019",
    publisher = "Association for Computing Machinery",
    pages = "1441--1450",
    doi = "10.1145/3357384.3357895"
}

@inproceedings{hstu,
    title = "Actions Speak Louder than Words: Trillion-Parameter Sequential Transducers for Generative Recommendations",
    author = "Zhai, Jiaqi and Liao, Lucy and Liu, Xing and Wang, Yueming and Li, Rui and Cao, Xuan and Gao, Leon and Gong, Zhaojie and Gu, Fangda and He, Jiayuan and Lu, Yinghai and Shi, Yu",
    booktitle = "Proceedings of the 41st International Conference on Machine Learning",
    series = "Proceedings of Machine Learning Research",
    volume = "235",
    year = "2024",
    publisher = "PMLR",
    pages = "58484--58509"
}

@article{ssd4rec,
    title = "{SSD4R}ec: A Structured State Space Duality Model for Efficient Sequential Recommendation",
    author = "Zhang, Yifeng and Qu, Haohao and Ning, Liangbo and Fan, Wenqi and Li, Qing",
    journal = "ACM Transactions on Information Systems",
    volume = "44",
    number = "2",
    year = "2025",
    pages = "1--26",
    doi = "10.1145/3773038"
}

@article{recsurvey,
    title = "Recommender Systems in the Era of Large Language Models ({LLM}s)",
    author = "Zhao, Zihuai and Fan, Wenqi and Li, Jiatong and Liu, Yunqing and Mei, Xiaowei and Wang, Yiqi and Wen, Zhen and Wang, Fei and Zhao, Xiangyu and Tang, Jiliang and Li, Qing",
    journal = "IEEE Transactions on Knowledge and Data Engineering",
    volume = "36",
    number = "11",
    year = "2024",
    pages = "6889--6907",
    doi = "10.1109/TKDE.2024.3392335"
}

@inproceedings{tallrec,
    title = "{TALLR}ec: An Effective and Efficient Tuning Framework to Align Large Language Model with Recommendation",
    author = "Bao, Keqin and Zhang, Jizhi and Zhang, Yang and Wang, Wenjie and Feng, Fuli and He, Xiangnan",
    booktitle = "Proceedings of the 17th ACM Conference on Recommender Systems",
    year = "2023",
    publisher = "Association for Computing Machinery",
    pages = "1007--1014",
    doi = "10.1145/3604915.3608857"
}

@inproceedings{llara,
    title = "{LL}a{RA}: Large Language-Recommendation Assistant",
    author = "Liao, Jiayi and Li, Sihang and Yang, Zhengyi and Wu, Jiancan and Yuan, Yancheng and Wang, Xiang and He, Xiangnan",
    booktitle = "Proceedings of the 47th International ACM SIGIR Conference on Research and Development in Information Retrieval",
    year = "2024",
    publisher = "Association for Computing Machinery",
    pages = "1785--1795",
    doi = "10.1145/3626772.3657690"
}

@inproceedings{rella,
    title = "{ReLL}a: Retrieval-enhanced Large Language Models for Lifelong Sequential Behavior Comprehension in Recommendation",
    author = "Lin, Jianghao and Shan, Rong and Zhu, Chenxu and Du, Kounianhua and Chen, Bo and Quan, Shigang and Tang, Ruiming and Yu, Yong and Zhang, Weinan",
    booktitle = "Proceedings of the ACM Web Conference 2024",
    year = "2024",
    publisher = "Association for Computing Machinery",
    pages = "3497--3508",
    doi = "10.1145/3589334.3645467"
}

@article{instructrec,
    title = "Recommendation as Instruction Following: A Large Language Model Empowered Recommendation Approach",
    author = "Zhang, Junjie and Xie, Ruobing and Hou, Yupeng and Zhao, Wayne Xin and Lin, Leyu and Wen, Ji-Rong",
    journal = "ACM Transactions on Information Systems",
    volume = "43",
    number = "5",
    year = "2025",
    pages = "1--37",
    doi = "10.1145/3708882"
}

@article{collm,
    title = "{C}o{LLM}: Integrating Collaborative Embeddings Into Large Language Models for Recommendation",
    author = "Zhang, Yang and Feng, Fuli and Zhang, Jizhi and Bao, Keqin and Wang, Qifan and He, Xiangnan",
    journal = "IEEE Transactions on Knowledge and Data Engineering",
    volume = "37",
    number = "5",
    year = "2025",
    pages = "2329--2340",
    doi = "10.1109/TKDE.2025.3540912"
}

@inproceedings{binllm,
    title = "Text-like Encoding of Collaborative Information in Large Language Models for Recommendation",
    author = "Zhang, Yang and Bao, Keqin and Yan, Ming and Wang, Wenjie and Feng, Fuli and He, Xiangnan",
    booktitle = "Proceedings of the 62nd Annual Meeting of the Association for Computational Linguistics (Volume 1: Long Papers)",
    month = aug,
    year = "2024",
    address = "Bangkok, Thailand",
    publisher = "Association for Computational Linguistics",
    url = "https://aclanthology.org/2024.acl-long.497/",
    doi = "10.18653/v1/2024.acl-long.497",
    pages = "9181--9191"
}

@inproceedings{kgrag,
    title = "Knowledge Graph Retrieval-Augmented Generation for {LLM}-based Recommendation",
    author = "Wang, Shijie and Fan, Wenqi and Feng, Yue and Lin, Shanru and Ma, Xinyu and Wang, Shuaiqiang and Yin, Dawei",
    booktitle = "Proceedings of the 63rd Annual Meeting of the Association for Computational Linguistics (Volume 1: Long Papers)",
    month = jul,
    year = "2025",
    address = "Vienna, Austria",
    publisher = "Association for Computational Linguistics",
    url = "https://aclanthology.org/2025.acl-long.1317/",
    doi = "10.18653/v1/2025.acl-long.1317",
    pages = "27152--27168"
}

@inproceedings{c2kd,
    title = "{C}2{KD}: Cross-layer and Cross-head Knowledge Distillation for Small Language Model-based Recommendation",
    author = "Chen, Xiao and Ma, Changyi and Fan, Wenqi and Zhang, Zhaoxiang and Li, Qing",
    booktitle = "Findings of the Association for Computational Linguistics: ACL 2025",
    month = jul,
    year = "2025",
    address = "Vienna, Austria",
    publisher = "Association for Computational Linguistics",
    url = "https://aclanthology.org/2025.findings-acl.917/",
    doi = "10.18653/v1/2025.findings-acl.917",
    pages = "17827--17838"
}

@inproceedings{rerec,
    title = "{R}e{R}ec: Reasoning-Augmented {LLM}-based Recommendation Assistant via Reinforcement Fine-tuning",
    author = "Huang, Jiani and Wang, Shijie and Ning, Liangbo and Fan, Wenqi and Li, Qing",
    booktitle = "Proceedings of the 64th Annual Meeting of the Association for Computational Linguistics (Volume 1: Long Papers)",
    month = jul,
    year = "2026",
    address = "San Diego, California, United States",
    publisher = "Association for Computational Linguistics",
    url = "https://aclanthology.org/2026.acl-long.964/",
    doi = "10.18653/v1/2026.acl-long.964",
    pages = "21040--21055"
}

@inproceedings{recbench,
    title = "Towards Next-Generation Recommender Systems: A Benchmark for Personalized Recommendation Assistant with {LLM}s",
    author = "Huang, Jiani and Wang, Shijie and Ning, Liangbo and Fan, Wenqi and Wang, Shuaiqiang and Yin, Dawei and Li, Qing",
    booktitle = "Proceedings of the Nineteenth ACM International Conference on Web Search and Data Mining",
    year = "2026",
    publisher = "Association for Computing Machinery",
    pages = "217--226",
    doi = "10.1145/3773966.3777954"
}

@article{interecagent,
    title = "Recommender {AI} Agent: Integrating Large Language Models for Interactive Recommendations",
    author = "Huang, Xu and Lian, Jianxun and Lei, Yuxuan and Yao, Jing and Lian, Defu and Xie, Xing",
    journal = "ACM Transactions on Information Systems",
    volume = "43",
    number = "4",
    year = "2025",
    pages = "1--33",
    doi = "10.1145/3731446"
}

@article{recagent,
    title = "User Behavior Simulation with Large Language Model-based Agents",
    author = "Wang, Lei and Zhang, Jingsen and Yang, Hao and Chen, Zhiyuan and Tang, Jiakai and Zhang, Zeyu and Chen, Xu and Lin, Yankai and Sun, Hao and Song, Ruihua and Zhao, Xin and Xu, Jun and Dou, Zhicheng and Wang, Jun and Wen, Ji-Rong",
    journal = "ACM Transactions on Information Systems",
    volume = "43",
    number = "2",
    year = "2025",
    pages = "1--37",
    doi = "10.1145/3708985"
}

@inproceedings{iagent,
    title = "i{A}gent: {LLM} Agent as a Shield between User and Recommender Systems",
    author = "Xu, Wujiang and Shi, Yunxiao and Liang, Zujie and Ning, Xuying and Mei, Kai and Wang, Kun and Zhu, Xi and Xu, Min and Zhang, Yongfeng",
    booktitle = "Findings of the Association for Computational Linguistics: ACL 2025",
    month = jul,
    year = "2025",
    address = "Vienna, Austria",
    publisher = "Association for Computational Linguistics",
    url = "https://aclanthology.org/2025.findings-acl.928/",
    doi = "10.18653/v1/2025.findings-acl.928",
    pages = "18056--18084"
}

@inproceedings{memrec,
    title = "{M}em{R}ec: Collaborative Memory-Augmented Agentic Recommender System",
    author = "Chen, Weixin and Zhao, Yuhan and Huang, Jingyuan and Ye, Zihe and Ju, Mingxuan and Zhao, Tong and Shah, Neil and Chen, Li and Zhang, Yongfeng",
    booktitle = "Proceedings of the 64th Annual Meeting of the Association for Computational Linguistics (Volume 1: Long Papers)",
    month = jul,
    year = "2026",
    address = "San Diego, California, United States",
    publisher = "Association for Computational Linguistics",
    url = "https://aclanthology.org/2026.acl-long.2061/",
    doi = "10.18653/v1/2026.acl-long.2061",
    pages = "44515--44544"
}

@article{remem,
    title = "{R}e{M}em: Rethinking Perception and Memory in Long-Context Recommendation Agents",
    author = "Qu, Haohao and Jing, Yongcheng and Chan, Chun Hin and Lin, Shanru and Fan, Wenqi and Tao, Dacheng",
    journal = "arXiv preprint arXiv:2609.37311",
    year = "2026"
}

@inproceedings{agentcf,
    title = "{A}gent{CF}: Collaborative Learning with Autonomous Language Agents for Recommender Systems",
    author = "Zhang, Junjie and Hou, Yupeng and Xie, Ruobing and Sun, Wenqi and McAuley, Julian and Zhao, Wayne Xin and Lin, Leyu and Wen, Ji-Rong",
    booktitle = "Proceedings of the ACM Web Conference 2024",
    year = "2024",
    publisher = "Association for Computing Machinery",
    pages = "3679--3689",
    doi = "10.1145/3589334.3645537"
}

@article{covemem,
    title = "When Memory Takes Gradients: Collaborative Vector Memory for Agentic Recommender Systems",
    author = "Chen, Hanchong and Tang, Xing and Li, Lingjie and Shan, Xiongfeng and He, Xiuqiang",
    journal = "arXiv preprint arXiv:2608.26895",
    year = "2026"
}

@article{mars,
    title = "Agentic Recommender System with Hierarchical Belief-State Memory",
    author = "Shen, Xiang and Zhou, Yuhang and Wu, Yifan and Zhao, Zhuokai and Lin, Siyu and Huang, Lei and Zhong, Qianqian and Zhang, Lizhu and Zhang, Benyu and Fan, Xiangjun and Yan, Hong",
    journal = "arXiv preprint arXiv:2605.14401",
    year = "2026"
}

@inproceedings{rmm,
    title = "In Prospect and Retrospect: Reflective Memory Management for Long-term Personalized Dialogue Agents",
    author = "Tan, Zhen and Yan, Jun and Hsu, I-Hung and Han, Rujun and Wang, Zifeng and Le, Long and Song, Yiwen and Chen, Yanfei and Palangi, Hamid and Lee, George and Iyer, Anand Rajan and Chen, Tianlong and Liu, Huan and Lee, Chen-Yu and Pfister, Tomas",
    booktitle = "Proceedings of the 63rd Annual Meeting of the Association for Computational Linguistics (Volume 1: Long Papers)",
    month = jul,
    year = "2025",
    address = "Vienna, Austria",
    publisher = "Association for Computational Linguistics",
    url = "https://aclanthology.org/2025.acl-long.413/",
    doi = "10.18653/v1/2025.acl-long.413",
    pages = "8416--8439"
}

@inproceedings{locomo,
    title = "Evaluating Very Long-Term Conversational Memory of {LLM} Agents",
    author = "Maharana, Adyasha and Lee, Dong-Ho and Tulyakov, Sergey and Bansal, Mohit and Barbieri, Francesco and Fang, Yuwei",
    booktitle = "Proceedings of the 62nd Annual Meeting of the Association for Computational Linguistics (Volume 1: Long Papers)",
    month = aug,
    year = "2024",
    address = "Bangkok, Thailand",
    publisher = "Association for Computational Linguistics",
    url = "https://aclanthology.org/2024.acl-long.747/",
    doi = "10.18653/v1/2024.acl-long.747",
    pages = "13851--13870"
}

@inproceedings{mem0,
    title = "{M}em0: Building Production-Ready {AI} Agents with Scalable Long-Term Memory",
    author = "Chhikara, Prateek and Khant, Dev and Aryan, Saket and Singh, Taranjeet and Yadav, Deshraj",
    booktitle = "ECAI 2025",
    series = "Frontiers in Artificial Intelligence and Applications",
    year = "2025",
    publisher = "IOS Press",
    doi = "10.3233/FAIA251160"
}

@inproceedings{agemem,
    title = "Agentic Memory: Learning Unified Long-Term and Short-Term Memory Management for Large Language Model Agents",
    author = "Yu, Yi and Yao, Liuyi and Xie, Yuexiang and Tan, Qingquan and Feng, Jiaqi and Li, Yaliang and Wu, Libing",
    booktitle = "Proceedings of the 64th Annual Meeting of the Association for Computational Linguistics (Volume 1: Long Papers)",
    month = jul,
    year = "2026",
    address = "San Diego, California, United States",
    publisher = "Association for Computational Linguistics",
    url = "https://aclanthology.org/2026.acl-long.981/",
    doi = "10.18653/v1/2026.acl-long.981",
    pages = "21457--21483"
}

@inproceedings{rmt,
    title = "Recurrent Memory Transformer",
    author = "Bulatov, Aydar and Kuratov, Yury and Burtsev, Mikhail",
    booktitle = "Advances in Neural Information Processing Systems",
    volume = "35",
    year = "2022",
    publisher = "Curran Associates, Inc.",
    pages = "11079--11091",
    doi = "10.52202/068431-0805"
}

@inproceedings{autocompressor,
    title = "Adapting Language Models to Compress Contexts",
    author = "Chevalier, Alexis and Wettig, Alexander and Ajith, Anirudh and Chen, Danqi",
    booktitle = "Proceedings of the 2023 Conference on Empirical Methods in Natural Language Processing",
    month = dec,
    year = "2023",
    address = "Singapore",
    publisher = "Association for Computational Linguistics",
    url = "https://aclanthology.org/2023.emnlp-main.232/",
    doi = "10.18653/v1/2023.emnlp-main.232",
    pages = "3829--3846"
}

@inproceedings{gist,
    title = "Learning to Compress Prompts with Gist Tokens",
    author = "Mu, Jesse and Li, Xiang and Goodman, Noah",
    booktitle = "Advances in Neural Information Processing Systems",
    volume = "36",
    year = "2023",
    publisher = "Curran Associates, Inc.",
    pages = "19327--19352",
    doi = "10.52202/075280-0848"
}

@inproceedings{icae,
    title = "In-context Autoencoder for Context Compression in a Large Language Model",
    author = "Ge, Tao and Hu, Jing and Wang, Lei and Wang, Xun and Chen, Si-Qing and Wei, Furu",
    booktitle = "The Twelfth International Conference on Learning Representations",
    year = "2024"
}

@inproceedings{memoryllm,
    title = "{MEMORYLLM}: Towards Self-Updatable Large Language Models",
    author = "Wang, Yu and Gao, Yifan and Chen, Xiusi and Jiang, Haoming and Li, Shiyang and Yang, Jingfeng and Yin, Qingyu and Li, Zheng and Li, Xian and Yin, Bing and Shang, Jingbo and McAuley, Julian",
    booktitle = "Proceedings of the 41st International Conference on Machine Learning",
    series = "Proceedings of Machine Learning Research",
    volume = "235",
    year = "2024",
    publisher = "PMLR",
    pages = "50453--50466"
}

@inproceedings{pcc,
    title = "Pretraining Context Compressor for Large Language Models with Embedding-Based Memory",
    author = "Dai, Yuhong and Lian, Jianxun and Huang, Yitian and Zhang, Wei and Zhou, Mingyang and Wu, Mingqi and Xie, Xing and Liao, Hao",
    booktitle = "Proceedings of the 63rd Annual Meeting of the Association for Computational Linguistics (Volume 1: Long Papers)",
    month = jul,
    year = "2025",
    address = "Vienna, Austria",
    publisher = "Association for Computational Linguistics",
    url = "https://aclanthology.org/2025.acl-long.1394/",
    doi = "10.18653/v1/2025.acl-long.1394",
    pages = "28715--28732"
}

@inproceedings{lpm,
    title = "Latent Personal Memory: Represent Personal Memory as Dynamic Soft Prompts",
    author = "Das, Debrup and Amballa, Avinash and Saidutta, Yashas Malur and Srinivasan, Vijay and Kulkarni, Vivek and Chappidi, Srinivas",
    booktitle = "Findings of the Association for Computational Linguistics: EMNLP 2026",
    month = oct,
    year = "2026",
    address = "Budapest, Hungary",
    publisher = "Association for Computational Linguistics",
    url = "https://aclanthology.org/2026.findings-emnlp.624/",
    doi = "10.18653/v1/2026.findings-emnlp.624",
    pages = "13113--13128"
}

@inproceedings{tiger,
    title = "Recommender Systems with Generative Retrieval",
    author = "Rajput, Shashank and Mehta, Nikhil and Singh, Anima and Hulikal Keshavan, Raghunandan and Vu, Trung and Heldt, Lukasz and Hong, Lichan and Tay, Yi and Tran, Vinh and Samost, Jonah and Kula, Maciej and Chi, Ed and Sathiamoorthy, Maheswaran",
    booktitle = "Advances in Neural Information Processing Systems",
    volume = "36",
    year = "2023",
    publisher = "Curran Associates, Inc.",
    pages = "10299--10315",
    doi = "10.52202/075280-0452"
}

@inproceedings{vqrec,
    title = "Learning Vector-Quantized Item Representation for Transferable Sequential Recommenders",
    author = "Hou, Yupeng and He, Zhankui and McAuley, Julian and Zhao, Wayne Xin",
    booktitle = "Proceedings of the ACM Web Conference 2023",
    year = "2023",
    publisher = "Association for Computing Machinery",
    pages = "1162--1171",
    doi = "10.1145/3543507.3583434"
}

@inproceedings{lcrec,
    title = "Adapting Large Language Models by Integrating Collaborative Semantics for Recommendation",
    author = "Zheng, Bowen and Hou, Yupeng and Lu, Hongyu and Chen, Yu and Zhao, Wayne Xin and Chen, Ming and Wen, Ji-Rong",
    booktitle = "2024 IEEE 40th International Conference on Data Engineering (ICDE)",
    year = "2024",
    publisher = "IEEE",
    pages = "1435--1448",
    doi = "10.1109/ICDE60146.2024.00118"
}

@article{tokenrec,
    title = "{T}oken{R}ec: Learning to Tokenize {ID} for {LLM}-Based Generative Recommendations",
    author = "Qu, Haohao and Fan, Wenqi and Zhao, Zihuai and Li, Qing",
    journal = "IEEE Transactions on Knowledge and Data Engineering",
    volume = "37",
    number = "10",
    year = "2025",
    pages = "6216--6231",
    doi = "10.1109/TKDE.2025.3599265"
}

@inproceedings{ccfrec,
    title = "Bridging Textual-Collaborative Gap through Semantic Codes for Sequential Recommendation",
    author = "Liu, Enze and Zheng, Bowen and Zhao, Wayne Xin and Wen, Ji-Rong",
    booktitle = "Proceedings of the 31st ACM SIGKDD Conference on Knowledge Discovery and Data Mining V.2",
    year = "2025",
    publisher = "Association for Computing Machinery",
    pages = "1788--1798",
    doi = "10.1145/3711896.3736869"
}

@inproceedings{dgrec,
    title = "Diffusion Generative Recommendation with Continuous Tokens",
    author = "Qu, Haohao and Lin, Shanru and Ding, Yujuan and Wang, Yiqi and Fan, Wenqi",
    booktitle = "Proceedings of the ACM Web Conference 2026",
    year = "2026",
    publisher = "Association for Computing Machinery",
    pages = "7259--7270",
    doi = "10.1145/3774904.3792428"
}

@inproceedings{softvqvae,
    title = "{S}oft{VQ}-{VAE}: Efficient 1-Dimensional Continuous Tokenizer",
    author = "Chen, Hao and Wang, Ze and Li, Xiang and Sun, Ximeng and Chen, Fangyi and Liu, Jiang and Wang, Jindong and Raj, Bhiksha and Liu, Zicheng and Barsoum, Emad",
    booktitle = "2025 IEEE/CVF Conference on Computer Vision and Pattern Recognition (CVPR)",
    year = "2025",
    publisher = "IEEE",
    pages = "28358--28370",
    doi = "10.1109/CVPR52734.2025.02641"
}

@inproceedings{vitvqgan,
    title = "Vector-quantized Image Modeling with Improved {VQGAN}",
    author = "Yu, Jiahui and Li, Xin and Koh, Jing Yu and Zhang, Han and Pang, Ruoming and Qin, James and Ku, Alexander and Xu, Yuanzhong and Baldridge, Jason and Wu, Yonghui",
    booktitle = "The Tenth International Conference on Learning Representations",
    year = "2022"
}

@article{qwen3,
    title = "{Q}wen3 Technical Report",
    author = "Yang, An and Li, Anfeng and Yang, Baosong and Zhang, Beichen and Hui, Binyuan and Zheng, Bo and Yu, Bowen and Gao, Chang and Huang, Chengen and Lv, Chenxu and Zheng, Chujie and Liu, Dayiheng and others",
    journal = "arXiv preprint arXiv:2505.09388",
    year = "2025"
}

@article{qwen3embedding,
    title = "{Q}wen3 Embedding: Advancing Text Embedding and Reranking Through Foundation Models",
    author = "Zhang, Yanzhao and Li, Mingxin and Long, Dingkun and Zhang, Xin and Lin, Huan and Yang, Baosong and Xie, Pengjun and Yang, An and Liu, Dayiheng and Lin, Junyang and Huang, Fei and Zhou, Jingren",
    journal = "arXiv preprint arXiv:2506.05176",
    year = "2025"
}

@inproceedings{memgen,
    title = "{M}em{G}en: Weaving Generative Latent Memory for Self-Evolving Agents",
    author = "Zhang, Guibin and Fu, Muxin and Yan, Shuicheng",
    booktitle = "The Fourteenth International Conference on Learning Representations",
    year = "2026",
    url = "https://openreview.net/forum?id=vI56m4Iu4e"
}

@inproceedings{mem1,
    title = "{MEM1}: Learning to Synergize Memory and Reasoning for Efficient Long-Horizon Agents",
    author = "Zhou, Zijian and Qu, Ao and Wu, Zhaoxuan and Kim, Sunghwan and Prakash, Alok and Rus, Daniela and Zhao, Jinhua and Low, Bryan Kian Hsiang and Liang, Paul Pu",
    booktitle = "The Fourteenth International Conference on Learning Representations",
    year = "2026",
    url = "https://openreview.net/forum?id=XY8AaxDSLb"
}

@inproceedings{flashmem,
    title = "{F}lash{M}em: Distilling Intrinsic Latent Memory via Computation Reuse",
    author = "Hou, Yubo and Chen, Zhisheng and Wan, Tao and Qin, Zengchang",
    booktitle = "Findings of the Association for Computational Linguistics: ACL 2026",
    month = jul,
    year = "2026",
    address = "San Diego, California, United States",
    publisher = "Association for Computational Linguistics",
    url = "https://aclanthology.org/2026.findings-acl.230/",
    doi = "10.18653/v1/2026.findings-acl.230",
    pages = "4687--4705"
}
	
	\appendix
	\setcounter{table}{0}
	\renewcommand{\thetable}{A\arabic{table}}
	
	\section{Semantic--Collaborative Codebook}\label{app:scc}

This appendix gives the full design of SCC, summarized by Eq.~\eqref{eq:sccmain} in Section~\ref{sec:scc}. The item code is $\mathbf{Z}_j$ and the pooled code is $\bar{\mathbf{z}}_j$; we write $\mathrm{sim}(\cdot,\cdot)$ for cosine similarity, $\mathrm{sg}[\cdot]$ for stop-gradient, and $\mathbb{H}(\cdot)$ for Shannon entropy.

\textbf{Design motivation.} A direct approach is to vector-quantize an item representation into a few discrete codes \citep{tokenrec}. Hard quantization maps each subspace to one codeword, so different items can collapse to the same representation, and training relies on straight-through estimation, codebook loss, and commitment loss. The addressing signal also matters. If only collaborative representations address the codebook, an item with no interactions cannot be encoded, which contradicts the open-world goal. If only semantic representations address it, the collaborative information that the encoder can learn is bounded by the conditional expectation $\mathbb{E}[\mathbf{e}^{\mathrm{cf}} \mid \mathbf{s}]$, so the part of an item's audience that text cannot explain is lost. SCC follows a simple principle: semantic and collaborative signals address the codebook jointly, and semantics alone address it when collaboration is missing.

\subsection{Semantic and Collaborative Representations}

\textbf{Semantic representation.} For item $j \in \mathcal{V}$, a frozen pretrained encoder $\mathcal{E}_{\mathrm{sem}}$ maps $o_j$ to a fixed-size vector:

\begin{equation}\label{eq:sem}
\begin{adjustbox}{max width=\linewidth}
$\displaystyle \mathbf{s}_j = \mathcal{E}_{\mathrm{sem}}(o_j) \in \mathbb{R}^{d_s}.$
\end{adjustbox}
\end{equation}

The encoder can be any sentence-embedding model; it is frozen throughout training. The item text is a fixed template of title, description, and metadata and contains no interaction statistics.

\textbf{Collaborative representation.} On the bipartite graph $\mathcal{G}$, a LightGCN-style encoder $\mathcal{E}_{\mathrm{cf}}$ learns high-order collaborative representations from interactions alone \citep{lightgcn}. Let $\mathcal{N}_i$ be the neighbors of node $i$ and $L_g$ the number of propagation layers. Propagation and layer aggregation are

\begin{equation}\label{eq:cf}
\begin{adjustbox}{max width=0.86\linewidth}
$\displaystyle \begin{aligned}
\mathbf{e}^{(l+1)}_i &= \sum_{i' \in \mathcal{N}_i} \frac{1}{\sqrt{|\mathcal{N}_i|\,|\mathcal{N}_{i'}|}}\, \mathbf{e}^{(l)}_{i'}, \\
\mathbf{e}^{\mathrm{cf}}_i &= \frac{1}{L_g + 1} \sum_{l=0}^{L_g} \mathbf{e}^{(l)}_i \in \mathbb{R}^{d_q}.
\end{aligned}$
\end{adjustbox}
\end{equation}

Here $i$ can be a user node or an item node. The encoder is trained with the Bayesian personalized ranking (BPR) objective \citep{bpr}. For an item with no interaction in the training graph, the collaborative representation is unavailable; we set the indicator $\mathbb{1}^{\mathrm{cf}}_j = 0$, and $\mathbb{1}^{\mathrm{cf}}_j = 1$ otherwise.

\subsection{Jointly Addressed K-way Soft Quantization}

\textbf{Masking.} To make the encoder robust to description noise and cross-platform phrasing, we apply element-wise random masking to the semantic representation during training \citep{tokenrec}:

\begin{equation}\label{eq:gate}
\begin{adjustbox}{max width=\linewidth}
$\displaystyle \mathbf{s}'_j = \mathbf{s}_j \odot \boldsymbol{\epsilon}, \qquad \boldsymbol{\epsilon} \sim \mathrm{Bernoulli}(1 - \rho)^{d_s},$
\end{adjustbox}
\end{equation}

where $\rho$ is the masking rate. No masking is applied at inference.

\textbf{Modality dropout and encoder input.} Let $\delta_j \in \{0, 1\}$ indicate whether the collaborative input participates in addressing. During training, an item with $\mathbb{1}^{\mathrm{cf}}_j = 1$ drops its collaborative input with probability $p_{\mathrm{drop}}$, so $\delta_j = \mathbb{1}^{\mathrm{cf}}_j \cdot \xi_j$ with $\xi_j \sim \mathrm{Bernoulli}(1 - p_{\mathrm{drop}})$; at inference, warm items blend the $\delta_j = 1$ and $\delta_j = 0$ (cold-path adapted) outputs by interaction count $n_j$ via Eq.~\eqref{eq:cache}, while cold items ($\mathbb{1}^{\mathrm{cf}}_j = 0$) use the adapted $\delta_j = 0$ path directly. Setting $\tilde{\mathbf{e}}^{\mathrm{cf}}_j = \mathbf{e}^{\mathrm{cf}}_j$ if $\delta_j = 1$ and $\tilde{\mathbf{e}}^{\mathrm{cf}}_j = \mathbf{0} \in \mathbb{R}^{d_q}$ if $\delta_j = 0$ (covering both absent cold embeddings and dropped warm inputs), the encoder input is

\begin{equation}\label{eq:joint}
\begin{adjustbox}{max width=\linewidth}
$\displaystyle \mathbf{x}_j = \left[\, \mathbf{s}'_j \,;\ \tilde{\mathbf{e}}^{\mathrm{cf}}_j \,;\ \delta_j \,\right],$
\end{adjustbox}
\end{equation}

where the final indicator distinguishes a missing collaborative representation from an actual zero collaborative vector. A cold item always has $\delta_j = 0$; a popular item whose collaborative input was dropped has the same input distribution, so the text-only addressing path is learned during training and matches inference.

\textbf{K-way encoding and soft posterior.} $K$ parallel sub-encoders $\{\mathrm{Enc}^k\}_{k=1}^{K}$ are multi-layer perceptrons (MLPs) that extract features from different subspaces. Each route has a learnable sub-codebook $\mathcal{C}^k = [\mathbf{c}^k_1; \dots; \mathbf{c}^k_{N_e}] \in \mathbb{R}^{N_e \times d_c}$. SCC does not perform a hard nearest-neighbor lookup. It applies a soft category posterior to each route and aggregates codewords by that posterior \citep{softvqvae}. SCC uses an $\ell_2$-normalized lookup \citep{vitvqgan} and cosine similarity as the logit. This makes the entropy depend on temperature rather than on the scale of the encoder output:

\begin{equation}\label{eq:softvq}
\begin{adjustbox}{max width=0.86\linewidth}
$\displaystyle \begin{aligned}
\hat{\mathbf{z}}^k_j &= \mathrm{Enc}^k(\mathbf{x}_j) \in \mathbb{R}^{d_c}, \quad k = 1, \dots, K, \\
\boldsymbol{\pi}^k_j &= \mathrm{Softmax}\left(\frac{[\mathrm{sim}(\hat{\mathbf{z}}^k_j, \mathbf{c}^k_n)]_{n=1}^{N_e}}{\tau_c}\right) \in \Delta^{N_e - 1}, \\
\mathbf{z}^k_j &= \|\hat{\mathbf{z}}^k_j\|_2 \cdot (\boldsymbol{\pi}^k_j)^\top \tilde{\mathcal{C}}^k \in \mathbb{R}^{d_c}.
\end{aligned}$
\end{adjustbox}
\end{equation}

Here $\tilde{\mathcal{C}}^k$ is the row-normalized sub-codebook, $\tau_c$ is the codebook temperature (annealed exponentially from $\tau_{\mathrm{start}}$ to $\tau_{\mathrm{end}}$), and $\Delta^{N_e-1}$ is the probability simplex. With squared Euclidean logits, the encoder could inflate $\|\hat{\mathbf{z}}^k_j\|$ and saturate the softmax, which would turn soft quantization into hard quantization. The item code is $\mathbf{Z}_j = [\mathbf{z}^1_j; \dots; \mathbf{z}^K_j] \in \mathbb{R}^{K \times d_c}$, with mean-pooled representation $\tilde{\mathbf{z}}_j = \frac{1}{K} \sum_{k=1}^{K} \mathbf{z}^k_j$ fed to the reconstruction decoders and normalized index $\bar{\mathbf{z}}_j = \mathrm{norm}(\tilde{\mathbf{z}}_j)$ used for code-space retrieval.

\textbf{Relation to hard vector quantization (VQ).} As $\tau_c \to 0^+$, $\boldsymbol{\pi}^k_j$ concentrates on the maximum-cosine prototype(s): it selects a single prototype when the maximum is unique, or averages the tied prototypes otherwise, while Eq.~\eqref{eq:softvq} preserves $\|\hat{\mathbf{z}}^k_j\|_2$ as a scale factor (approaching norm-scaled normalized hard VQ). For $\tau_c > 0$, each code is a continuous soft mixture of learnable prototypes in its subspace, mitigating discrete index collapse (though distinct items are not strictly prevented from mapping to the same code). Handling zero vectors via $\varepsilon$-clamped normalization $\mathrm{norm}(\mathbf{u}) = \mathbf{u}/\max(\|\mathbf{u}\|_2, \varepsilon)$ and $\mathrm{sim}(\mathbf{u}, \mathbf{v}) = \mathrm{norm}(\mathbf{u})^\top \mathrm{norm}(\mathbf{v})$ ($\varepsilon = 10^{-12}$ in \texttt{F.normalize}, $10^{-8}$ in \texttt{F.cosine\_similarity}), Eq.~\eqref{eq:softvq} is well-defined everywhere and smooth for all non-zero vectors, allowing end-to-end training without codebook loss, commitment loss, or straight-through estimation.

\subsection{Dual Reconstruction}

Following the K-to-1 decoder structure of TokenRec \citep{tokenrec}, SCC sends the mean-pooled code $\tilde{\mathbf{z}}_j$ to two decoders and reconstructs both representations over each mini-batch $\mathcal{B}$, evaluating the collaborative loss strictly on the warm subset $\mathcal{B}_{\mathrm{cf}} = \{j \in \mathcal{B} : \mathbb{1}^{\mathrm{cf}}_j = 1\}$:

\begin{equation}\label{eq:recon}
\begin{adjustbox}{max width=0.86\linewidth}
$\displaystyle \begin{aligned}
\mathbf{r}^{\mathrm{sem}}_j &= \mathrm{Dec}_{\mathrm{sem}}(\tilde{\mathbf{z}}_j), \qquad \mathbf{r}^{\mathrm{cf}}_j = \mathrm{Dec}_{\mathrm{cf}}(\tilde{\mathbf{z}}_j), \\
\mathcal{L}_{\mathrm{sem}} &= \frac{1}{|\mathcal{B}|}\sum_{j \in \mathcal{B}} \|\mathbf{s}_j - \mathbf{r}^{\mathrm{sem}}_j\|_2^2, \\
\mathcal{L}_{\mathrm{cf}} &= \begin{cases} \dfrac{1}{|\mathcal{B}_{\mathrm{cf}}|}\sum_{j \in \mathcal{B}_{\mathrm{cf}}} \left(1 - \mathrm{sim}(\mathbf{e}^{\mathrm{cf}}_j, \mathbf{r}^{\mathrm{cf}}_j)\right), & \mathcal{B}_{\mathrm{cf}} \neq \emptyset, \\ 0, & \mathcal{B}_{\mathrm{cf}} = \emptyset. \end{cases}
\end{aligned}$
\end{adjustbox}
\end{equation}

The two terms divide the work under modality dropout. For a popular item with $\delta_j = 1$, the collaborative representation participates in addressing, and the collaborative term makes the code retain it. For an item with $\delta_j = 0$ and $\mathbb{1}^{\mathrm{cf}}_j = 1$, the encoder uses only semantics, yet the output is still trained to recover $\mathbf{e}^{\mathrm{cf}}_j$, distilling collaborative knowledge into the semantic-to-code map. A cold item ($\mathbb{1}^{\mathrm{cf}}_j = 0$) participates only in $\mathcal{L}_{\mathrm{sem}}$; averaging $\mathcal{L}_{\mathrm{cf}}$ over $\mathcal{B}_{\mathrm{cf}}$ rather than $\mathcal{B}$ keeps the effective weight $\lambda_{\mathrm{cf}}$ invariant to the domain's cold-item ratio. At inference, a cold item's description goes through the same encoder with $\delta_j = 0$ and yields a code carrying a collaborative prior.

\textbf{Codebook utilization.} To discourage collapse onto a small subset of prototypes, we maximize the marginal entropy of each route's batch-averaged posterior, and combine the mini-batch terms into the SCC objective:

\begin{equation}\label{eq:scc}
\begin{adjustbox}{max width=0.86\linewidth}
$\displaystyle \begin{aligned}
\mathcal{L}_{\mathrm{ent}} &= -\frac{1}{K} \sum_{k=1}^{K} \mathbb{H}\!\left(\bar{\boldsymbol{\pi}}^k\right), \qquad \bar{\boldsymbol{\pi}}^k = \frac{1}{|\mathcal{B}|}\sum_{j \in \mathcal{B}} \boldsymbol{\pi}^k_j, \\
\mathcal{L}_{\mathrm{SCC}} &= \mathcal{L}_{\mathrm{sem}} + \lambda_{\mathrm{cf}} \mathcal{L}_{\mathrm{cf}} + \lambda_{\mathrm{ent}} \mathcal{L}_{\mathrm{ent}}.
\end{aligned}$
\end{adjustbox}
\end{equation}

Unlike the Kullback--Leibler (KL) term in SoftVQ-VAE, SCC does not minimize the conditional entropy $\frac{1}{|\mathcal{B}|}\sum_j \mathbb{H}(\boldsymbol{\pi}^k_j)$, as combining both terms maximizes mutual information and pushes posteriors toward one-hot clustering. Note that $\mathbb{H}(\bar{\boldsymbol{\pi}}^k)$ alone can reach its maximum $\log N_e$ even if every item outputs the same uniform posterior; in $\mathcal{L}_{\mathrm{SCC}}$, the dual reconstruction losses and temperature annealing keep per-item posteriors discriminative while $\mathcal{L}_{\mathrm{ent}}$ encourages broad prototype usage.

\subsection{Recommendation Fine-tuning and Cold-Path Adaptation}

Reconstruction alone does not by itself make the item a user will interact with next close in code space. SCC is therefore fine-tuned in two code-level steps without calling the LLM.

\textbf{Recommendation fine-tuning.} Within the collaborative-fit segment, we sample a cut and use up to 50 items before it as history; the next item is the target. We apply an InfoNCE loss on in-batch candidates using a smoothed history similarity ($0.3$ history centroid plus $0.7$ mean top-3 nearest history items):

\begin{equation}\label{eq:recscc}
\begin{adjustbox}{max width=\linewidth}
$\displaystyle \mathcal{L}_{\mathrm{rec\text{-}scc}} = -\log \frac{\exp\left(g(\mathcal{H}, v^+) / \tau_r\right)}{\sum_{v \in \mathcal{B}_{\mathrm{cand}}} \exp\left(g(\mathcal{H}, v) / \tau_r\right)},$
\end{adjustbox}
\end{equation}

where $g$ is that centroid-plus-top-3 history score, $\mathcal{B}_{\mathrm{cand}}$ contains in-batch targets and 512 uniformly sampled negatives, and $\tau_r$ is a temperature. Averaging the top-3 nearest history items provides smoother multi-item gradients for shaping the static code space, whereas Stage~2b's reader anchor (Eq.~\eqref{eq:retrieval}) uses the sharper top-1 maximum because the LLM readout vector $\hat{\mathbf{x}}_u$ already aggregates broader user context. This stage minimizes $\mathcal{L}_{\mathrm{SCC}} + \lambda_{\mathrm{rec}}\,\mathcal{L}_{\mathrm{rec\text{-}scc}}$, with $\mathcal{L}_{\mathrm{SCC}}$ from Eq.~\eqref{eq:scc}: reconstruction keeps a code faithful to both halves of an item, and the ranking term moves the item a user picks next towards the codes that user's history points to. Modality dropout ($p_{\mathrm{drop}} = 0.5$) remains active throughout this step so the encoder cannot over-rely on collaborative inputs, and all Stage~2b memory supervision and validation/test evaluations use strictly held-out supervision tails and future interactions that never appear in the Stage~0 collaborative-fit graph.

\textbf{Cold-path adapter.} A code produced by the semantic path alone ($\delta_j = 0$) still differs from the code of the same item produced by both paths, so cold items occupy a different region from user histories. We freeze SCC and train a zero-initialized residual adapter on the semantic input, $\mathbf{s}_j \mapsto \mathbf{s}_j + g_{\mathrm{ad}}(\mathbf{s}_j)$, to pull the two paths together on popular items:

\begin{equation}\label{eq:adapter}
\begin{adjustbox}{max width=\linewidth}
$\displaystyle \mathcal{L}_{\mathrm{ad}} = 1 - \mathrm{sim}\left(\bar{\mathbf{z}}_j\big|_{\delta_j = 0},\ \mathrm{sg}\big[\bar{\mathbf{z}}_j\big|_{\delta_j = 1}\big]\right).$
\end{adjustbox}
\end{equation}

At inference, a cold item is encoded through the adapted semantic path.

\subsection{Code Caching and Injection}

Once SCC is trained, it is frozen and codes are precomputed for all items. At caching time, the two paths are mixed by the item's interaction count $n_j$:

\begin{equation}\label{eq:cache}
\begin{adjustbox}{max width=0.86\linewidth}
$\displaystyle \begin{aligned}
\mathbf{z}^k_j &= \begin{cases} \gamma_j\, \mathbf{z}^k_j\big|_{\delta_j=1} + (1 - \gamma_j)\, \mathbf{z}^k_j\big|_{\delta_j=0}, & \mathbb{1}^{\mathrm{cf}}_j = 1, \\ \mathbf{z}^k_j\big|_{\delta_j=0}, & \mathbb{1}^{\mathrm{cf}}_j = 0, \end{cases} \\
\gamma_j &= \frac{n_j}{n_j + k_w},
\end{aligned}$
\end{adjustbox}
\end{equation}

and the cached normalized index $\bar{\mathbf{z}}_j = \mathrm{norm}(\frac{1}{K}\sum_k \mathbf{z}^k_j)$ is recomputed from the resulting $\mathbf{z}^k_j$. A cold item ($\mathbb{1}^{\mathrm{cf}}_j = 0$) uses the adapted semantic path directly without referencing a collaborative embedding. An item with very few interactions has a noisy collaborative representation and relies mostly on semantics, which also brings long-tail and cold items closer to user histories. During Stage~2b training, both $\mathbb{1}^{\mathrm{cf}}_j$ and $n_j$ come from the collaborative-fit graph; for test-time caching, LightGCN is warm-started and updated strictly on the full training graph (all training interactions $\mathcal{H}^{\mathrm{tr}}_u$, strictly excluding validation and test targets, matching the data split of LightGCN and SASRec in Table~\ref{tab:main}) so $\mathbb{1}^{\mathrm{cf}}_j$ and $n_j$ remain consistent across all training interactions. $k_w = 2$ is selected on validation. A new item is encoded by text normalization, $\mathcal{E}_{\mathrm{sem}}$, and SCC, and is written to the code library without retraining any module.

The two code forms have different roles. The $K$-way code enters the backbone through Eq.~\eqref{eq:inject} in the main text and keeps fine-grained information from multiple subspaces. The normalized pooled code $\bar{\mathbf{z}}_j$ is a metric-space representation outside the backbone and is used by the retrieval score in Section~\ref{sec:read}. Because the dual decoder reconstructs both semantic and collaborative representations from the pooled code $\tilde{\mathbf{z}}_j$ (whose $\ell_2$-normalized direction is $\bar{\mathbf{z}}_j$), similarities in that space have a consistent meaning.

\section{Training, Reading, and Serving Details}\label{app:train}

\textbf{Data split.} We use a leave-one-out protocol. The last interaction of each user is used for test, the second-to-last for validation, and the rest form the training history $\mathcal{H}^{\mathrm{tr}}_u$. To prevent transductive leakage from collaborative embeddings into Stage~2b targets, each user's $\mathcal{H}^{\mathrm{tr}}_u$ is split chronologically into a collaborative-fit prefix and a supervision tail of length $\max\big(3, \lceil 0.3\,|\mathcal{H}^{\mathrm{tr}}_u| \rceil\big)$ (at least one block of $W = 3$). The prefix builds the user--item bipartite graph $\mathcal{G} = (\mathcal{U} \cup \mathcal{V}, \mathcal{E})$; the tail provides training targets only. No supervision-tail interaction edge $(u, v)$ appears in the graph, preventing collaborative embeddings from leaking user supervision targets. Item text $o_j$ contains no interaction label and can encode every item, including items never interacted with during training.

\textbf{Stage 0: representation pretraining.} Freeze $\mathcal{E}_{\mathrm{sem}}$ and train $\mathcal{E}_{\mathrm{cf}}$ on the collaborative-fit graph with the BPR objective \citep{bpr}.

\textbf{Stage 1: codebook learning.} Train SCC with Eq.~\eqref{eq:scc}, fine-tune it for recommendation with Eq.~\eqref{eq:recscc}, train the cold-path adapter with Eq.~\eqref{eq:adapter}, then freeze SCC and cache codes for all items with Eq.~\eqref{eq:cache}.

\textbf{Stage 2a: code-language alignment.} Freeze the backbone and train $\phi_{\mathrm{in}}$, $\{\mathbf{w}_k\}$, and LoRA to generate an item's title and short fields from its $K$ code tokens (prompt: ``\texttt{Describe the item represented by these codes:}''), minimizing the language-model loss \citep{lcrec}. This uses catalog item texts only with zero interaction labels for cold items, matching a known-catalog interaction cold-start setting (while newly arriving items unseen in Stage~1/2a can be encoded inductively via $\mathcal{E}_{\mathrm{sem}}$ and frozen SCC without retraining, our main benchmarks specifically test known-catalog interaction cold start).

\textbf{Stage 2b: joint memory update and reading.} Freeze $\theta_0$, start from the Stage 2a parameters, and train all remaining parameters with the single objective of Eq.~\eqref{eq:next} (Section~\ref{sec:opt}); the fixed reading task prompt $P_{\mathrm{next}}$ is ``\texttt{Predict the next item the user will interact with.}'' followed by ``\texttt{User instruction: \{Q\}}'' when an instruction is present.

\textbf{Training window and memory chain.} For each user, we sample a training window $\mathcal{S} = (v_b, \dots, v_{b+n-1})$ with 1-based start $b \ge 1$ and length $n \le J_{\max}$ whose global end $b + n - 1$ lies in the supervision segment; the start $b$ is shifted forward by $0$ to $W - 1$ interactions so that block boundaries move along the sequence across epochs. We unroll one shared memory chain over $\mathcal{S}$ with Eq.~\eqref{eq:update} and obtain all intermediate states $\{\mathbf{m}^0, \mathbf{m}^1, \dots\}$.

\textbf{Per-position questions.} We sample at most $N_q$ prefix lengths $p$ with $W \le p < n$ whose \textbf{target} at global position $b + p$ lies in the supervision segment. Each such uninstructed question $q \in \mathcal{P}$ takes window prefix $\mathcal{H}_q = (v_b, \dots, v_{b+p-1})$ and predicts target $y_q = v_{b+p}$: the reader input follows Eq.~\eqref{eq:read} without $Q$, using memory $\mathbf{m}^{\lfloor p/W \rfloor}$ and tail $(v_{b + W\lfloor p/W \rfloor}, \dots, v_{b+p-1})$ (empty when $W \mid p$). From $\mathbf{h}_{\mathrm{next}}$ we obtain $\hat{\mathbf{x}}_q \in \mathbb{R}^d$ and compute the retrieval score $s_{q,a}$ for $a \in \mathcal{V}$ from $\mathcal{H}_q$ via Eq.~\eqref{eq:retrieval}. One shared memory chain serves all sampled questions, so positions do not repeat the update.

\textbf{Questions with instructions.} If the training window ends strictly before the end of the training history ($b + n - 1 < |\mathcal{H}^{\mathrm{tr}}_u|$) and global position $b + n$ lies in the supervision segment, we add one post-window question $q \in \mathcal{P}$ per user with prefix $\mathcal{H}_q = \mathcal{S}$ (length $p = n$) and target $y_q = v_{b+n}$: $[\mathbf{E}(\mathbf{m}^{\lfloor n/W \rfloor});\ \allowbreak \mathbf{X}_{\mathcal{T}_q};\ \allowbreak \mathrm{Emb}(P_{\mathrm{next}});\ \allowbreak \mathrm{Emb}(Q_{b+n});\ \allowbreak \mathbf{e}_{\mathrm{next}}]$ (omitting $Q_{b+n}$ when no filtered offline instruction exists for $v_{b+n}$), which matches Eq.~\eqref{eq:read} and is averaged equally with the uninstructed questions in $\mathcal{P}$ (with instruction dropout disabled, i.e., $0$, in main runs; because most supervision tails are shorter than the $N_q = 60$ cap, instructed questions account for $\approx$10\% of questions per batch). Matching InstructRec's own review-grounded LLM instruction construction, training and validation instructions are generated offline across supervision targets by Qwen3-8B (non-thinking mode, temperature 0.7, top-$p$ 0.9) using iAgent's prompt template and two few-shot examples \citep{iagent} from each user's persona and review of the target item, with 50/50 short/long length augmentation (one sentence $\le 40$ words vs.\ 4--6 sentences). Any generated instruction containing the target item's exact title (case-insensitive) is discarded ($\le 0.8\%$ filtered on Books and Goodreads; 3.0\% on Yelp). Test instructions come directly from the benchmark and are never used in training or instruction generation.

\textbf{Attention mask and position IDs.} Both RMU updates (Eq.~\eqref{eq:update}) and reading calls (Eq.~\eqref{eq:read}) run on Qwen3-8B with scaled dot-product attention (SDPA) and an explicit 4D additive attention mask over valid tokens. In each update step $[\mathbf{E}(\mathbf{m}^{t-1}); \mathbf{X}^{(t)}; \mathbf{P}]$ of length $L = 2M + KW$, the prefix $[\mathbf{E}(\mathbf{m}^{t-1}); \mathbf{X}^{(t)}]$ uses standard causal masking, while the final $M$ memory slot positions $\mathbf{P}$ attend to all valid preceding tokens and bidirectionally to one another; reading calls use causal masking over all valid tokens. For Rotary Position Embedding (RoPE), each backbone forward pass assigns contiguous \texttt{position\_ids} starting from $0$ across valid tokens only (via cumulative sums over the validity mask, so padding tokens never shift relative RoPE distances).

\textbf{Full-catalog softmax.} In Eq.~\eqref{eq:next}, $\mathcal{P}$ is the set of questions $q = (\mathcal{H}_q, Q_q, y_q)$ in the step and $\tau$ is a temperature. Unlike a 1-positive-9-negative ranking loss, the full-catalog objective does not depend on how negatives are constructed. It also has no shortcut based on the presence of collaborative signals.

\textbf{Gradient flow.} For each question $q \in \mathcal{P}$, $\mathcal{L}_{\mathrm{next}}$ back-propagates through the reader into its consumed state $\mathbf{m}^{\lfloor |\mathcal{H}_q|/W \rfloor}$, then along the memory chain $\mathbf{m}^t \to \mathbf{m}^{t-1} \to \cdots$; it also updates $\Delta\theta$, $\mathbf{P}$, $\phi_{\mathrm{mem}}$ (with its layer normalization), and $\mathbf{m}^0$ through the hidden states at the slot positions and the re-injection map. The updater is therefore driven directly by recommendation performance and learns what to remember for recommendation. $\phi_{\mathrm{in}}$ and $\{\mathbf{w}_k\}$ receive gradients from both the input side (Eq.~\eqref{eq:inject}) and the target side ($\bar{\mathbf{x}}_a$). $\mathbf{e}_{\mathrm{next}}$, $\phi_{\mathrm{out}}$, and $\alpha$ are updated by Eq.~\eqref{eq:next}. The frozen parameters are $\theta_0$, the semantic encoder, the collaborative encoder, and SCC.

\textbf{Truncated back-propagation.} During the single shared unroll of Eq.~\eqref{eq:update}, we periodically detach the recurrent state every $L_{\mathrm{bp}}$ blocks: before update step $t \ge 1$, we replace $\mathbf{m}^{t-1}$ with $\mathrm{sg}[\mathbf{m}^{t-1}]$ whenever $t > 1$ and $(t - 1) \equiv 0 \pmod{L_{\mathrm{bp}}}$. Consequently, a readout consuming $\mathbf{m}^s$ ($s \ge 1$) back-propagates through $((s - 1) \bmod L_{\mathrm{bp}}) + 1 \in \{1, \dots, L_{\mathrm{bp}}\}$ update blocks within its current segment (and strictly $1$ block when $L_{\mathrm{bp}} = 1$), bounding activation memory on long histories. Sampled readouts directly supervise only the states they consume, while earlier states in the same $L_{\mathrm{bp}}$-block segment receive multi-step gradients through the chain.

\textbf{Why a retrieval anchor.} $\hat{\mathbf{x}}_u$ is a single vector. When a user's interests are dispersed, it tends to point to their average and cannot express ``an item like one of these'' as a multi-modal match. In a training-free check on validation, fusing the LLM readout score with a codebook retrieval score outperforms either score alone. We therefore add a score that does not pass through the backbone and retrieves over the user's own history.

\textbf{Task outputs.} For ranking, sort $\mathcal{A}$ by $\ell_a$ and return $\arg\max_a \ell_a$. The output is always an existing item, so there is no title-generation hallucination and no string matching to extract an answer.

\textbf{Per-user state.} The LLM-side latent memory $\mathbf{m}_u \in \mathbb{R}^{M \times d}$, the tail $\mathcal{T}_u$, and the list of history item IDs (about 400 bytes for 100 4-byte integer IDs). The pooled codes used by the retrieval score live in the global read-only code library and are shared by all users.

\textbf{New interaction.} Append the item to the tail. When the tail reaches $W$ items, run one update with Eq.~\eqref{eq:update}, whose length is $2M + KW$, and clear the tail.

\textbf{Request.} Run one bounded-length LLM forward pass with Eq.~\eqref{eq:read}, whose length $M + K|\mathcal{T}_u| + |P_{\mathrm{next}}| + |Q| + 1$ ($0 \le |\mathcal{T}_u| \le W - 1$) is bounded independently of $J$ for a fixed instruction budget, and score all candidates with the readout vector. Outside the backbone, the exact history scan in Eq.~\eqref{eq:retrieval} performs $J \cdot |\mathcal{A}|$ dot products of dimension $d_c = 256$ over shared codes ($O(J|\mathcal{A}|d_c)$ work, sub-millisecond overhead included in the 43 ms request latency reported in Section~\ref{sec:efficiency}).

\textbf{Comparison.} A text memory that depends on the request pays $T$ updates, each prefilling $C + L_m$ tokens (where $C$ is the token length of one item-text block and $L_m$ is the memory length), plus $T L_m$ decoding steps; it keeps no per-user state. Reading the whole history as text pays the full item text of all $J$ items, hundreds of tokens each, at every request. Reading all $J$ compressed item codes without recurrent compression still pays $KJ$ tokens per request; with a prefix KV cache it keeps $KJ$ token states. LaMR pays $M + K|\mathcal{T}_u|$ history-side tokens per request, plus one update of $2M + KW = 28$ positions every $W$ interactions, and keeps $M \cdot d$ numbers plus the history IDs. A full-history code prefix cache costs 144 KiB (147.5 KB) per token, or 17.4 MiB (18.3 MB) for the median Goodreads user (31 items, i.e., 124 code tokens) under Qwen3-8B ($N_L = 36$, $n_{\mathrm{kv}} = 8$, $d_{\mathrm{head}} = 128$, bf16) with $K = 4$ and $M = 8$. The LaMR memory is 64 KiB ($8 \times 4096 \times 2 = 65{,}536$ bytes, reported as 64 KB in binary convention, 279$\times$ smaller) and does not grow with the history.

\textbf{Relation to prior work.} The collaborative encoder follows LightGCN \citep{lightgcn}, and the masked K-way tokenizer follows TokenRec \citep{tokenrec}. Soft category posteriors follow SoftVQ-VAE \citep{softvqvae}, and the $\ell_2$-normalized lookup follows ViT-VQGAN \citep{vitvqgan}. Code-language alignment follows LC-Rec \citep{lcrec}; learnable tokens that carry compressed information follow Gist \citep{gist}, and recurrent memory tokens follow RMT and AutoCompressor \citep{rmt,autocompressor}. Dense per-position supervision follows SASRec \citep{sasrec}. The novelty is the combination: a codebook addressed by both semantics and collaboration, a memory updated by the LLM in one forward pass, a retrieval anchor that enters training, and chain-wise next-item prediction along the memory chain.

\section{Datasets and Protocol}\label{app:data}

\textbf{Datasets.} We use three domains of InstructRec \citep{instructrec}. Goodreads has 11,734 users, 57,364 items, and 618,330 interactions (mean, median, and p90 history length 51.7, 31, and 105; mean 13.4k Full-text LLM prompt tokens per user). Books has 7,377 users, 141,420 items, and 207,759 interactions (27.2, 15, and 47; 14.5k tokens). Yelp has 2,950 users, 31,636 items, and 63,142 interactions (20.4, 15, and 36; 11.4k tokens). Books is the open-world domain: 73.2\% of test targets never appear in a training sequence (4.1\% on Goodreads and 44.5\% on Yelp). Yelp recommends local businesses rather than media items, so it tests whether the conclusions carry over to a different kind of item.

\textbf{Splits.} We use leave-one-out. The test input is the sequence without its last item, the target is the last item, and the instruction is the benchmark's real instruction. The validation input is the sequence without its last two items, the target is the second-to-last item, and the instruction is generated by our pipeline. The training history is the sequence without its last two items; the collaborative-fit segment builds the graph and the supervision segment provides targets.

\textbf{Candidates and metrics.} We omit InstructRec's fourth domain (MovieTV) because its interaction histories are short (mean 13.1, median 11, p90 20, with only 12 users having $\ge$50 interactions), making it unsuitable for long-horizon memory evaluation. The main protocol uses one positive and nine negatives matched by popularity bucket: item popularity is counted strictly on $\mathcal{H}^{\mathrm{tr}}$ and grouped into $\log_2$ frequency buckets (zero-interaction cold items form their own bucket; within-bucket counts differ by $<2\times$), sampling 9 negatives uniformly from the target's bucket outside the user's sequence (falling back to colder buckets when needed), because popularity alone ranks well on the official random-negative candidates (Pop reaches 0.673 H@1 on Goodreads). Random guessing gives H@1 = 0.100. We report H@1, H@3, N@3, H@5, and N@5, where H and N denote HitRate and NDCG; H@1 is the primary metric. Significance is a paired $t$-test over test users.

\textbf{Baselines.} We compare with four families of public external baselines. ID models are Pop, LightGCN \citep{lightgcn}, SASRec \citep{sasrec}, and BERT4Rec \citep{bert4rec}. Text retrieval without training uses BM25 with the instruction as query, and a dense retriever using $\ell_2$-normalized Qwen3-Embedding-0.6B embeddings in three variants: instruction cosine similarity (\texttt{Dense (instr.)}), history-centroid cosine similarity (\texttt{Dense (hist.)}), and their unweighted sum after per-query (10-candidate) z-score standardization (\texttt{Dense (instr.\ + hist.)}). Three LLM baselines use Qwen3-8B: the Vanilla LLM reads the titles of the 15 most recent items \citep{iagent}, the Full-text LLM reads the full text of every history item (histories beyond 32k tokens keep the most recent items), and TALLRec \citep{tallrec} fine-tunes Qwen3-8B with pointwise LoRA SFT ($r = 16$, lr $1\times 10^{-4}$, 4 users/step with 1 positive + 1 negative per user, 1,200 steps, seed 2026) following its original title-only setting (the 10 most recent item titles). Four memory agents maintain a text memory with additional LLM calls: iAgent and i$^2$Agent summarize the history through repeated prompting, MemRec organizes it as a memory graph, and ReMem regenerates a text memory after every three items (evaluated both in its base workflow and with multi-memory GRPO training) \citep{iagent,memrec,remem}. All agents run their official prompts and workflows on the same backbone; the only change is that their final answer is a ranking of the 10 candidates (Appendix~\ref{app:baselines}). The agents are evaluated on MemRec's public fixed sample of 1,000 test users per domain; all other methods use all test users, and LaMR is also reported on the same 1,000 users wherever it is compared with an agent. Internal architectural ablations (including replacing LaMR's latent memory with raw text history in the same fine-tuned reader) are detailed in Appendix~\ref{app:baselines}.

\textbf{Implementation.} The backbone is Qwen3-8B \citep{qwen3} (36 layers, hidden size 4096). We freeze the backbone and train a LoRA adapter shared by updating and reading. SCC uses $K = 4$ routes, and RMU uses $M = 8$ memory positions and $W = 3$ items per block. The semantic encoder is Qwen3-Embedding-0.6B \citep{qwen3embedding}; the collaborative encoder is a three-layer LightGCN with 64 dimensions. All runs use one NVIDIA H20 (96 GB) in bf16.

\textbf{Multi-seed stability.} Repeating Stage~2b training across three random seeds (2026, 2027, 2028) yields low variance on all three domains: Books achieves $0.7223 \pm 0.0105$ H@1 ($0.8283 \pm 0.0061$ N@3, $0.9596 \pm 0.0021$ H@5), Goodreads achieves $0.5517 \pm 0.0018$ H@1 ($0.7061 \pm 0.0005$ N@3, $0.9181 \pm 0.0009$ H@5), and Yelp achieves $0.6181 \pm 0.0088$ H@1 ($0.7820 \pm 0.0049$ N@3, $0.9687 \pm 0.0033$ H@5), confirming that single-seed Table~\ref{tab:main} results are representative and stable.

\section{Hyperparameters}\label{app:hparams}

Table~\ref{tab:hparams} lists the settings used across all stages of the main experiments. All runs use Qwen3-8B with a frozen backbone and one LoRA adapter shared by updating and reading. On the 3,000-user Goodreads sensitivity subset (baseline $M = 8, W = 3$: Test H@1 = 0.5211), varying either memory slots ($M = 4$: 0.5007; $M = 16$: 0.5104) or block size ($W = 1$: 0.4936; $W = 6$: 0.5085) lowers H@1 by 0.011 to 0.028, confirming that $M = 8, W = 3$ lies at a well-behaved optimum.

\begin{table*}[!t]
\centering
\footnotesize
\setlength{\tabcolsep}{5pt}
\begin{adjustbox}{max width=\textwidth}
\begin{tabular}{llll}
\toprule
\multicolumn{2}{c}{\itshape (a) Stage 2a / 2b: Alignment and LaMR (RMU)} & \multicolumn{2}{c}{\itshape (b) Stage 0 / 1: LightGCN and SCC} \\
\cmidrule(lr){1-2}\cmidrule(lr){3-4}
\midrule
Codes per item $K$ & 4 & LightGCN layers $L_g$ / dim $d_q$ & 3 / 64 (BPR, valid early stop) \\
Memory slots $M$ & 8 & Routes $K$ / prototypes per route $N_e$ & 4 / 256 \\
Items per block $W$ & 3 & Code dimension $d_c$ & 256 \\
Max training window $J_{\max}$ & 1,400 items & Modality dropout $p_{\mathrm{drop}}$ & 0.5 \\
Collaborative-fit / supervision split & last $\max(3, \lceil 0.3|\mathcal{H}^{\mathrm{tr}}_u| \rceil)$ & Input masking rate $\rho$ & 0.2 \\
LoRA rank / scaling $\alpha_{\mathrm{LoRA}}$ & 16 / 32 & Codebook temperature $\tau_{\mathrm{start}} \to \tau_{\mathrm{end}}$ & 1.0 $\to$ 0.1 \\
Readout temperature $\tau$ & 0.07 & Weights $\lambda_{\mathrm{cf}}$ / $\lambda_{\mathrm{ent}}$ & 1.0 / 0.1 \\
Retrieval weight $\alpha$ (init.) / centroid mix $\lambda$ & 1.0 / 0.3 & Fine-tuning $\lambda_{\mathrm{rec}}$ / $\tau_r$ & 1.0 / 0.05 \\
Next-item questions per user $N_q$ & 60 & Gate scale $k_w$ & 2 \\
Back-propagation depth $L_{\mathrm{bp}}$ & 4 blocks & Reconstruction stage & 60 epochs, batch 1,024, lr 1e-3 \\
Stage 2a alignment & 1--2 ep., batch 128, $\le$ 48 tok, lr 1e-4 / 3e-4 & Recommendation fine-tuning & 3,000 steps, 256 users $\times$ 50 items, 512 neg., lr 3e-4 \\
Stage 2b batch users & 16 & Cold-path adapter & 2,000 steps, lr 1e-3 \\
Stage 2b lr, LoRA / interface / head & 1e-4 / 3e-4 / 1e-3 & & \\
Gradient clipping & 1.0 & & \\
Users, Books / Goodreads / Yelp & 7,377 / 11,734 / 2,950 & & \\
Steps, Books / Goodreads / Yelp & 3,000 / 8,000 / 4,800 & & \\
\bottomrule
\end{tabular}
\end{adjustbox}
\caption{Hyperparameters across all stages of the main experiments. (a) Stage 2a code--language alignment (1 epoch on Books/Goodreads, 2 on Yelp; lr 1e-4 for LoRA, 3e-4 for interface) and Stage 2b LaMR (RMU) joint training. (b) Stage 0 LightGCN and Stage 1 SCC (recommendation fine-tuning samples 512 negatives uniformly from $\mathcal{V}$ with semantic masking $\rho = 0.2$ and annealed $\tau_c$, followed by cold-path alignment on warm items). Non-backbone modules: $\mathrm{Enc}_k$, $\mathrm{Dec}_{\mathrm{sem}}$, $\mathrm{Dec}_{\mathrm{cf}}$, and $g_{\mathrm{ad}}$ are 2-layer GELU MLPs (hidden width 1,024); $\phi_{\mathrm{in}}$, $\phi_{\mathrm{mem}}$, and $\phi_{\mathrm{out}}$ are LayerNorm + linear projections. Values in the same cell follow the listed order.}
\label{tab:hparams}
\end{table*}

\section{Baseline Adaptation}\label{app:baselines}

All LLM baselines use Qwen3-8B in bf16 with vLLM and the thinking mode disabled. In Table~\ref{tab:t2}, \texttt{GPU-s / req.} measures batched throughput time divided by evaluated requests on one dedicated H20 (batch size 32 for LaMR; vLLM continuous batching for text baselines), whereas \texttt{Latency} measures dedicated single-request (batch size 1) median wall-clock time. The agents run their official prompts and workflows; the changes needed for our protocol are listed below. In every case, an output that is not a full ranking of the 10 candidates keeps the parsed prefix, and the missing candidates are appended in a random order with a fixed seed. Across all evaluated LLM and agent baselines, complete parse failures are at most 0.07\% (0.0\% in nearly all runs), and partial rankings occur in 0.1\%--1.3\% of test users on Books and Goodreads (3.2\%--6.0\% for plain LLMs and 0.1\%--0.5\% for agents on Yelp).

\textbf{Vanilla LLM and Full-text LLM.} For Vanilla LLM and Full-text LLM, one prompt lists the history in chronological order, the instruction, and the 10 candidates, each given by its full item text, and asks for the 10 letters in order of preference, with greedy decoding. The Vanilla LLM lists the titles of the 15 most recent items; the Full-text LLM lists the full item text of every history item (capped at the 2,048 tokens the semantic encoder reads, the same text the codebook encodes) and keeps the most recent items when the prompt would exceed 32,768 tokens.

\textbf{TALLRec.} Following the original setting of \citet{tallrec}, we apply pointwise LoRA supervised fine-tuning ($r = 16$, $\alpha_{\mathrm{LoRA}} = 32$) on Qwen3-8B (bf16, non-thinking mode) using the same training split and instructions as LaMR, with zero LaMR components (no SCC codebook, no collaborative embeddings, and no retrieval anchor). Each prompt represents items by title only, listing the 10 most recent historical item titles in chronological order, the user instruction, and a single candidate item's title, supervised with next-token cross-entropy on ``Yes'' (positive) vs.\ ``No'' (popularity-matched negative, 1:1 balanced). At evaluation, each of the 10 candidates is scored by $\log P(\text{``Yes''}) - \log P(\text{``No''})$ using exact shared-prefix KV caching across the user's 10 candidates.

\textbf{iAgent and i$^2$Agent.} Prompts and the multi-step workflow follow the official code. The official retry condition uses the label; we retry when the output is not a permutation of the candidates, at most three times. Prompts are given in the user role, and the static interest of iAgent keeps the most recent items when it exceeds 60,000 characters.

\textbf{MemRec.} The official memory-graph pipeline is run on the public 1,000-user sample with our popularity-matched candidates, replacing only the backbone with Qwen3-8B and the candidate source while keeping all official prompts and memory-graph operations unchanged.

\textbf{ReMem and ReMem (GRPO)$^{\ddagger}$.} We run the official inference path with memory reasoning. The content is the persona followed by the history items (title, description, and review) in chronological order, keeping the 50 most recent history items as stated in ReMem's paper. Every three items, the LLM reads the problem, the previous memory, and the next block of items, and generates a new memory that replaces the old one, using the official prompt and the inference sampling settings stated in its paper (temperature 0.2, min-$p$ 0.1, up to 5,000 new tokens). The final step reads only the final memory and the candidates. The official final question asks for one title and is graded by an external LLM judge; we ask for a ranking of the 10 candidates inside a \texttt{boxed\{\}} marker and compute the ranking metrics directly. The official model is a 4-bit Qwen3-VL-8B; we use the same bf16 Qwen3-8B as every other row, without the optical character recognition (OCR) perception module, which is not part of our setting. For ReMem (GRPO)$^{\ddagger}$, we additionally train Qwen3-8B LoRA ($r = 16$) on the identical training split and offline-synthesized training instructions as LaMR with 10 rounds of multi-memory GRPO (32 users per round, group size $G = 4$ rollouts per user, trajectory-level ranking reward shared across memory-update and final-ranking turns, and KL regularization to the reference model), then evaluate the trained checkpoint on the identical 1,000-user test sample. Because each round rolls out and back-propagates through multi-turn text memory rewrites, these 10 rounds (320 users) consume $\approx$7.0 GPU-hours on Goodreads ($\approx$6.2 h policy updates plus $\approx$0.9 h vLLM rollouts), $\approx$2.8 GPU-hours on Books, and $\approx$4.0 GPU-hours on Yelp ($\approx$3.5 h policy updates plus rollouts) on one H20 GPU.

\textbf{Memory-form ablations (full SCC codes and raw text history).} For the memory-form comparisons in Table~\ref{tab:t3}(a), we keep LaMR's exact Qwen3-8B LoRA rank, training split, instructions, SCC candidate encoding, retrieval-anchor formulation $\alpha \cdot s_a$, and full-catalog softmax loss. \texttt{LaMR w/ full SCC codes ($4J$ tok, no RMU)} keeps Stage-1 SCC item tokenization ($K = 4$) and feeds all $4J$ history codes directly into the causal LLM reader without RMU compression (trained with teacher-forced next-item prediction and the same retrieval anchor). \texttt{LaMR w/ raw text history ($\le$ 4k)} removes both SCC history compression and RMU and feeds variable-length uncompressed item texts in chronological order. Because 8,192-token full-text sequences trigger OOM on a 96 GB H20 during LoRA training even at batch size 1 with per-layer gradient checkpointing (reaching 94.5 GB), both training and evaluation use the largest standard power-of-two context that fits in memory (4,096 tokens, retaining the most recent complete history items inside the budget and computing the retrieval anchor over those retained items so the reader never accesses items beyond its 4k window).

\end{document}